\documentclass[aps, prd, reprint, twocolumn, superscriptaddress]{revtex4-2}
\usepackage{amsmath}
\usepackage{amssymb}
\usepackage{graphicx}
\usepackage{color}
\usepackage{times}
\usepackage{euscript}
\usepackage{amsthm}
\usepackage{amsfonts}
\usepackage[english]{babel}
\usepackage[T1]{fontenc}
\usepackage{epstopdf}
\usepackage{multirow,makecell,array}
\usepackage{mathtools}
\usepackage[dvipsnames]{xcolor}

\makeatletter
\newcommand{\varoverset}[2]{\binrel@{#2}%
 \binrel@@{\mathop{\vphantom{M}{#2}}\limits^{#1}}}
\makeatother

\begin{document}

\title{Spatial quantum kinetic equations for pair production by static electric potential steps}

\author{I.~A.~Aleksandrov}
\email{i.aleksandrov@spbu.ru}
\affiliation{Department of Physics, Saint Petersburg State University, Universitetskaya Naberezhnaya 7/9, Saint Petersburg 199034, Russia}
\affiliation{Ioffe Institute, Politekhnicheskaya Street 26, Saint Petersburg 194021, Russia}

\author{A.~Kudlis}
\email{akudlis@hi.is}
\affiliation{Science Institute, University of Iceland, Dunhagi 3, IS-107 Reykjavik, Iceland}

\begin{abstract}
We derive a system of spatial quantum kinetic equations describing electron-positron pair production by static electric potential steps. Two complementary reductions of the Dirac equation make the spin degeneracy explicit and connect scalar in and out modes to a fixed two-component representation. We show that three real mode bilinears obey a closed first-order system. Unit-flux initial data and an asymptotic overlap determine the mean pair number per spin and channel, from which we obtain the outgoing particle fluxes and densities in the asymptotic regions. We analyze complementary approximation schemes, including exponential midpoint and Magnus methods for coherent propagation, the locally constant field approximation, semiclassical estimates, and the first field-gradient correction to the leading tunneling action. Numerical solutions of the kinetic equations reproduce the exact spatial Sauter spectrum. For this profile, the locally constant field approximation overestimates the integrated rate near the production threshold even when the integration is restricted to the Klein zone. Finally, we discuss the extension of the framework to stationary junctions in gapped two-dimensional Dirac materials.
\end{abstract}

\maketitle


\section{Introduction} \label{sec:introduction}

Vacuum pair production in an electric background is a fundamental nonperturbative prediction of quantum electrodynamics (QED). Its foundations were laid by Sauter's relativistic treatment~\cite{sauter_zphys_1931}, the effective-action analysis of Heisenberg and Euler~\cite{heisenberg_zphys_1936}, and Schwinger's proper-time calculation~\cite{schwinger_1951}. For a weak constant electric field of magnitude $E$, the leading contribution contains the suppression factor $\exp(-\pi E_\mathrm c/E)$, where $E_\mathrm c=m^2c^3/(|e|\hbar)$, $m$ is the electron mass, and $e<0$ is its charge. The effect remains one of the central problems in strong-field QED; its relation to intense-laser physics and broader theoretical developments is reviewed in Refs.~\cite{di_piazza_rmp_2012,gelis_ppnp_2016,gonoskov_rmp_2022,fedotov_physrep_2023}.

Spatially homogeneous, time-dependent electric fields admit an initial-value description in which each canonical momentum mode evolves independently. The Dirac equation can then be recast as quantum kinetic equations (QKEs) for an adiabatic occupation and its coherences. This framework was developed in Refs.~\cite{mamaev_trunov_1979,mostepanenko_1980,GMM,schmidt_ijmpe_1998,kluger_prd_1998,schmidt_prd_1999}, following earlier semiclassical and oscillator descriptions~\cite{brezin_prd_1970,popov_jetp_1972}. The phase-space formulation of Ref.~\cite{bialynicki_birula_prd_1991} and subsequent comparisons~\cite{dumlu_prd_2009,hebenstreit_prd_2010,fedotov_prd_2011} connect kinetic, scattering, and Wigner descriptions. Kinetic methods also accommodate arbitrary polarization and spin-resolved observables~\cite{aleksandrov_epjst_2020,aleksandrov_prr_2024,aleksandrov_prd_2024_2}. In particular, Ref.~\cite{aleksandrov_prr_2024} derives a ten-component system directly from Dirac modes and establishes its equivalence to the Dirac--Heisenberg--Wigner formulation. A complementary Heisenberg-operator derivation and a treatment of renormalized observables are given in Ref.~\cite{aleksandrov_prd_2026}. Recent studies of pair production in time-dependent electric fields have examined spin-resolved momentum distributions~\cite{hu_prd_2024,majczak_prd_2024,jiang_prd_2026}, helicity correlations between the created electron and positron~\cite{majczak_pra_2026}, and helicity asymmetries in rotating bichromatic fields~\cite{baksheev_npb_2026}.

Spatial inhomogeneity can alter particle spectra and integrated yields. Exact-mode and Wigner calculations demonstrate these effects in backgrounds depending on both space and time~\cite{ruf_prl_2009,hebenstreit_prl_2011,aleksandrov_prd_2016,aleksandrov_prd_2017,aleksandrov_prd_2018,lv_pra_2018,aleksandrov_prd_2019,aleksandrov_prd_2020,kohlfuerst_prl_2022,kohlfuerst_prd_2024}. General space-time dependence typically requires coupled momentum modes or phase-space transport equations rather than independent ordinary differential equations.

A useful intermediate setup is a static electric field that varies only along its own direction. Its historical starting points include Klein's potential-step analysis~\cite{klein_zphys_1929_2} and Sauter's treatment of the Klein paradox~\cite{sauter_zphys_1932}. In the field-theoretic description, pair production occurs in the Klein zone, where the asymptotic particle continua overlap. A transverse channel opens only when the potential-energy difference exceeds twice the transverse energy. Nikishov's barrier-scattering analysis~\cite{nikishov_npb_1970} and the nonperturbative construction of Gavrilov and Gitman~\cite{gavrilov_prd_2016,gavrilov_prd_2016_2} provide the modes, connection coefficients, and canonical in/out interpretation. Subsequent studies address weak inhomogeneity, statistical states, and regularized observables~\cite{gavrilov_prd_2019,gavrilov_pra_2019,adorno_epjc_2020,gavrilov_epjc_2020,breev_epjc_2023,breev_prd_2024}. We emphasize here that this spatial scattering problem is not obtained from the temporal-background construction~\cite{fradkin_gitman_shvartsman,gavrilov_prd_1996} by simply exchanging $x$ and $t$.

The locally constant field approximation (LCFA) provides a complementary description when the field varies sufficiently slowly over the relevant formation region. Its accuracy depends on both the background and the observable. Slowly varying temporal and spatial fields are treated separately in Refs.~\cite{hebenstreit_prdr_2008,gavrilov_prd_2017,gavrilov_prd_2019,aleksandrov_symmetry,sevostyanov_prd_2021,aleksandrov_sevostyanov_2025,aleksandrov_prd_2019}. Spectral comparisons show why a small Keldysh parameter alone need not ensure high relative accuracy~\cite{aleksandrov_prd_2019,aleksandrov_sevostyanov_2025}; exact spatial Sauter results permit analogous tests~\cite{gavrilov_prd_2016,chervyakov_ppn_2018,tkachev_pra_2025}.

Here we derive a closed system of equations for the real mode bilinears and show how its solution determines the canonical asymptotic pair spectrum. Two complementary spin reductions relate the scalar second-order modes to two identical blocks of the original Dirac equation. Unit-flux initial data and a reciprocal endpoint-overlap formula complete the initial-value prescription. Appendix~\ref{app:brief_instructions} provides brief, self-contained instructions for using the spatial QKEs, including all definitions, initial data, and the extraction of the pair spectrum.

We also relate coherent propagation schemes to semiclassical and locally constant descriptions. Exponential midpoint and Magnus methods approximate the propagator of the prescribed background. The leading Wentzel--Kramers--Brillouin (WKB) action instead retains the full potential profile in a semiclassical tunneling estimate. Expanding its field dependence gives the locally constant exponent and an action correction. The spatial Sauter solution separates the errors due to action truncation and asymptotic matching. We also perform numerical calculations beyond the analytically solvable Sauter-step scenario.

The same algebra also applies to stationary junctions in two-dimensional Dirac materials~\cite{allor_prd_2008,gavrilov_prd_2012}, providing an additional motivation for the present study. We summarize the corresponding reduction for a gapped Dirac model in Appendix~\ref{app:dirac_materials}. This stationary setting should be distinguished from the time-dependent kinetic and radiation problems considered in Refs.~\cite{smolyansky_particles_2019,smolyansky_particles_2020,gavrilov_universe_2020,aleksandrov_arxiv_2026}.

The paper has the following structure. Section~\ref{sec:dirac_reduction} specifies the background and spin reductions. In Section~\ref{sec:inout}, we discuss the in/out modes and particle observables. In Sec.~\ref{sec:qke}, we derive the QKEs and their initial-value prescription. In Sec.~\ref{sec:analytic_checks}, we develop the coherent propagation schemes, exact benchmarks, and semiclassical and local approximations. In Sec.~\ref{sec:numerical_strategy}, we compare numerical spectra and rates with the approximations and examine their dependence on the field profile. Sections~\ref{sec:discussion} and \ref{sec:conclusions} discuss the scope and summarize the analytic and numerical results. Throughout, $\hbar=c=1$, $\alpha=e^2/(4\pi)$, and $g^{\mu\nu}=\mathrm{diag}(1,-1,-1,-1)$, except where units are restored explicitly. The position vector is $\mathbf x=(x,y,z)^{\mathrm t}$.


\section{Dirac equation and reduction to scalar modes}\label{sec:dirac_reduction}

\subsection{Static background and conserved mode labels}

The Dirac equation in the presence of a scalar potential $A_0 (x)$ reads
\begin{equation}
i \partial_t \Psi (t, \mathbf{x}) = \big [ \boldsymbol{\alpha}\cdot(-i\boldsymbol{\nabla}) + \beta m + eA_0 (x) \big ] \Psi (t, \mathbf{x}).
\end{equation}
We introduce the potential energy $U(x)=eA_0(x)$ and assume
\begin{equation}
U(x < x_\mathrm{L}) = U_\mathrm{L},\qquad U(x > x_\mathrm{R}) = U_\mathrm{R} > U_\mathrm{L}
\end{equation}
with $U(x)$ real and nondecreasing in $(x_\mathrm L,x_\mathrm R)$. Piecewise-smooth profiles are allowed, with interface matching specified in Sec.~\ref{sec:coherent_cells}. The Dirac equation can be written as
\begin{equation}
\big [i \gamma^\mu \partial_\mu - m - U(x) \gamma^0 \big ] \Psi (t, \mathbf{x}) = 0.
\end{equation}
Invariance under translations in time and in the transverse directions allows us to write the stationary modes as
\begin{equation}
\Psi (t, \mathbf{x}) = \frac{1}{(2\pi)^{3/2}} \, \mathrm{e}^{-ip_0 t} \mathrm{e}^{i \mathbf{p}_\perp\mathbf{x}_\perp} \Phi(x).
\label{eq:Psi_Phi}
\end{equation}
The reduced bispinor $\Phi(x)$ satisfies
\begin{equation}
i \alpha_x \Phi'(x) = [\boldsymbol{\alpha}_\perp\cdot\mathbf{p}_\perp + \beta m - \pi_0 (x)] \Phi (x),
\label{eq:dirac_Phi}
\end{equation}
where $\pi_0 (x) \equiv p_0 - U(x)$.

The spin dependence can be treated explicitly for an arbitrary scalar potential of the specified form. Next, we compare the second-order reduction used in Refs.~\cite{gavrilov_prd_2016,gavrilov_prd_2016_2} with a fixed-basis reduction of the original first-order equation. The latter supplies the variables of the spatial QKEs.

\subsection{Reduction via the second-order equation}

Choose an orthonormal basis $\{ V_+, V_-\}$ of the $\alpha_x = -1$ eigenspace:
\begin{equation}
\alpha_x V_s = -V_s,\qquad V_s^\dagger V_{s'} = \delta_{ss'}.
\end{equation}
The label $s=\pm1$ distinguishes two basis vectors in this eigenspace. The full wave function is reconstructed as
\begin{equation}
\Phi_{n, s} (x) = [ \pi_0 (x) - i \alpha_x \partial_x + \boldsymbol{\alpha}_\perp\cdot\mathbf{p}_\perp + \beta m] \big [ V_s \chi_{n} (x) \big ],
\label{eq:Phi_ansatz_chi}
\end{equation}
where $n \equiv (p_0, \mathbf{p}_\perp)$ and $\chi_{n} (x)$ is a scalar function. The Dirac equation~\eqref{eq:dirac_Phi} takes the form
\begin{equation}
\chi_{n}'' (x) = [\pi_\perp^2 - \pi_0^2 (x) + ieE(x)] \chi_{n} (x),
\label{eq:chi_eq}
\end{equation}
where $\pi_\perp=\sqrt{m^2+\mathbf p_\perp^2}>0$ and $E(x)=-A_0'(x)$ is the longitudinal electric field. The scalar equation is independent of $s$. Define
\begin{equation}
h_\perp (\mathbf{p}_\perp) \equiv \boldsymbol{\alpha}_\perp\cdot\mathbf{p}_\perp + \beta m,\qquad M (\mathbf{p}_\perp) \equiv \frac{h_\perp (\mathbf{p}_\perp)}{\pi_\perp}.
\label{eq:M_definition}
\end{equation}
Note that $M^2 = \mathbb{I}_4$, where $\mathbb{I}_4$ is the four-by-four identity matrix. According to Eq.~\eqref{eq:Phi_ansatz_chi}, the wave function is then given by
\begin{equation}
\Phi_{n, s} (x) = \phi_{n}^{(1)} (x) V_s + \phi_{n}^{(2)} (x) MV_s,
\label{eq:Phi_V}
\end{equation}
where the scalar functions $\phi_{n}^{(1)} (x)$ and $\phi_{n}^{(2)} (x)$ depend on $p_0$ and $\mathbf{p}_\perp$ and can be written explicitly in terms of $\chi_{n} (x)$,
\begin{align}
\phi_{n}^{(1)} (x) &= i\chi_{n}' (x) + \pi_0 (x) \chi_{n} (x), \label{eq:phi1}\\
\phi_{n}^{(2)} (x) &= \pi_\perp \chi_{n} (x). \label{eq:phi2}
\end{align}
The inverse relation to Eq.~\eqref{eq:Phi_ansatz_chi} follows directly from Eqs.~\eqref{eq:Phi_V} and \eqref{eq:phi2} and reads
\begin{equation}
\chi_n (x) = \frac{1}{\pi_\perp} \, V_s^\dagger M \Phi_{n, s} (x).
\label{eq:chi_from_Phi}
\end{equation}
We next reduce the original first-order equation.

\subsection{Reduction of the original Dirac equation}

In the second approach, we work directly with Eq.~\eqref{eq:dirac_Phi}. We introduce two eigenvectors of the matrix $M$ in Eq.~\eqref{eq:M_definition} with eigenvalue $+1$:
\begin{equation}
M w_s = w_s,\qquad w_s^\dagger w_{s'} = \delta_{s s'}.
\label{eq:ws_def}
\end{equation}
We suppress the dependence of $M$ and $w_s$ on $\mathbf p_\perp$. Since $\{\alpha_x,M\}=0$, the vectors $w_s$ and $\alpha_xw_s$ span a two-dimensional subspace $\mathcal H_s$ which is invariant under both $\alpha_x$ and $M$. Accordingly, Eq.~\eqref{eq:dirac_Phi} can be solved within the two subspaces $\mathcal{H}_s$ independently,
\begin{equation}
\Phi_{n, s} (x) = \psi_{n}^{(1)} (x) w_s + \psi_{n}^{(2)} (x) \alpha_x w_s.
\label{eq:Phi_w}
\end{equation}
The representations~\eqref{eq:Phi_V} and \eqref{eq:Phi_w} are related explicitly. Anticommutation implies that the $\alpha_x=-1$ and $M=+1$ eigenspaces are distinct. Given an orthonormal basis $\{V_s\}$ of the former, a convenient aligned basis of the latter is
\begin{equation}
w_s = \frac{\mathbb{I}_4 + M}{\sqrt{2}} \, V_s,\qquad s = \pm 1.
\label{eq:w_V_rel}
\end{equation}
One can directly verify that the relations~\eqref{eq:ws_def} are satisfied (to this end, one should note that $V_s^\dagger M V_{s'} = 0$). We also find
\begin{equation}
\alpha_x w_s = \frac{M - \mathbb{I}_4}{\sqrt{2}} \, V_s.
\end{equation}
With the above choice, we obtain
\begin{align}
\phi_{n}^{(1)} &= \frac{1}{\sqrt{2}} \, \big ( \psi_{n}^{(1)} - \psi_{n}^{(2)} \big ), \label{eq:phi_psi_1} \\
\phi_{n}^{(2)} &= \frac{1}{\sqrt{2}} \, \big ( \psi_{n}^{(1)} + \psi_{n}^{(2)} \big ). \label{eq:phi_psi_2}
\end{align}
The relation~\eqref{eq:w_V_rel} can also be written as
\begin{equation}
w_s = \frac{\mathbb{I}_4 - M \alpha_x}{\sqrt{2}} \, V_s \equiv \mathcal{U} V_s.
\label{eq:w_V_rel_U}
\end{equation}
Here $\mathcal{U}$ is a unitary operator in the whole four-dimensional space, i.e., it is a unitary extension of $(\mathbb{I}_4 + M)/\sqrt{2}$ acting on the $\alpha_x = -1$ eigenspace. Unitarity becomes obvious once we note that $\mathcal{U} = \exp [ -(\pi/4) M \alpha_x]$.

As was shown above, the necessary scalar modes within the previous approach are constructed by solving Eq.~\eqref{eq:chi_eq}. Within the $\mathcal{H}_s$ subspace, it is convenient to formulate the problem in terms of the following two-component function:
\begin{equation}
\psi_{n} (x) = \begin{pmatrix}
\psi_{n}^{(1)}\\
\psi_{n}^{(2)}
\end{pmatrix}.
\end{equation}
One directly finds
\begin{align}
\psi_{n}' (x) &= K_n (x) \psi_{n} (x), \label{eq:psi_eq} \\
K_n (x) &\equiv i\pi_0 (x) \sigma_x - \pi_\perp \sigma_y.
\label{eq:K_def}
\end{align}
Equation~\eqref{eq:psi_eq} is a first-order system for two components, whereas Eq.~\eqref{eq:chi_eq} is a second-order scalar equation. The solutions of Eqs.~\eqref{eq:chi_eq} and \eqref{eq:psi_eq} generating the same full wave function $\Phi_{n, s} (x)$ are related by
\begin{align}
\psi_{n}^{(1)} (x) &= \frac{1}{\sqrt{2}} \, \big \{ [\pi_\perp + \pi_0 (x)] \chi_{n} (x) + i \chi_{n}' (x) \big \}, \label{eq:psi_n_1_chi} \\
\psi_{n}^{(2)} (x) &= \frac{1}{\sqrt{2}} \, \big \{ [\pi_\perp - \pi_0 (x)] \chi_{n} (x) - i \chi_{n}' (x) \big \}. \label{eq:psi_n_2_chi}
\end{align}

We next summarize the in/out construction based on Eq.~\eqref{eq:chi_eq} and Refs.~\cite{gavrilov_prd_2016,gavrilov_prd_2016_2}, before using the first-order reduction to derive the QKEs.


\section{In-out formalism and pair production}\label{sec:inout}

\subsection{In and out modes and their relationship}

For pair production by a supercritical step, we assume $\mathbb{U} \equiv U_\mathrm{R} - U_\mathrm{L} > 2m$ and focus on the so-called Klein zone~\cite{gavrilov_prd_2016,gavrilov_prd_2016_2},
\begin{equation}
U_\mathrm{L} + \pi_\perp < p_0 < U_\mathrm{R} - \pi_\perp.
\label{eq:klein_zone_p0}
\end{equation}
This interval exists only for $2 \pi_\perp < \mathbb{U}$, so the transverse momentum $\mathbf{p}_\perp$ has a sufficiently small magnitude,
\begin{equation}
|\mathbf{p}_\perp| < |\mathbf{p}_\perp|_{\mathrm{max}} = \sqrt{(\mathbb{U}/2)^2 - m^2}.
\end{equation}
We use the representation~\eqref{eq:Phi_ansatz_chi} and, following Refs.~\cite{gavrilov_prd_2016,gavrilov_prd_2016_2}, define two sets of one-particle solutions by specifying their asymptotic behavior as follows
\begin{align}
{}_\zeta \chi_{n} (x < x_\mathrm{L}) &= {}_\zeta C_{n} \mathrm{e}^{i\zeta p_\mathrm{L} (x - x_\mathrm{L})}, \label{eq:chi_asym_L} \\
{}^\zeta \chi_{n} (x > x_\mathrm{R}) &= {}^\zeta C_{n} \mathrm{e}^{i\zeta p_\mathrm{R} (x - x_\mathrm{R})}. \label{eq:chi_asym_R}
\end{align}
Here $\zeta=\pm1$ labels the sign of the asymptotic longitudinal momentum, and
\begin{equation}
p_{\mathrm{L/R}} = \sqrt{\pi_0^2 (x_\mathrm{L/R}) - \pi_\perp^2} > 0.
\end{equation}
The corresponding full wave functions ${}_\zeta \Psi_{p_0, \mathbf{p}_\perp,s} (t, \mathbf{x})$ and ${}^\zeta \Psi_{p_0, \mathbf{p}_\perp,s} (t, \mathbf{x})$ are normalized according to the following flux convention:
\begin{align}
\big ( {}_\zeta \Psi_{n,s}, {}_\kappa \Psi_{n',s'} \big ) &= \zeta \delta_{\zeta \kappa} \delta_{s s'} \delta_{n n'}, \label{eq:sp_L} \\
\big ( {}^\zeta \Psi_{n,s}, {}^\kappa \Psi_{n',s'} \big ) &= - \zeta \delta_{\zeta \kappa} \delta_{s s'} \delta_{n n'}, \label{eq:sp_R}
\end{align}
where
\begin{align}
\big ( \Psi_1, \Psi_2 \big ) &\equiv \int\limits_{-\infty}^{\infty} \! dt \, \int\limits_{\mathbb R^2} \! d\mathbf{x}_\perp \, \Psi_1^\dagger (t, \mathbf{x}) \alpha_x \Psi_2 (t, \mathbf{x}), \label{eq:sp_def} \\
\delta_{n n'} &\equiv \delta (p_0 - p_0') \delta^{(2)} (\mathbf{p}_\perp - \mathbf{p}_\perp').
\end{align}
To ensure these relations, it is only necessary to properly choose the normalization constants in Eqs.~\eqref{eq:chi_asym_L} and \eqref{eq:chi_asym_R}. The indefinite products on $x=\mathrm{const}$ are conserved under the stationary distributional normalization. Choosing the normalization constants real and positive gives
\begin{align}
{}_{\zeta}C_{n}&=\frac{1}{\sqrt{2p_\mathrm{L}[\pi_0(x_\mathrm{L})-\zeta p_\mathrm{L}]}},\label{eq:C_flux_L}\\
{}^{\zeta}C_{n}&=\frac{1}{\sqrt{2p_\mathrm{R}|\pi_0(x_\mathrm{R})-\zeta p_\mathrm{R}|}}.\label{eq:C_flux_R}
\end{align}
The denominators are positive in the Klein zone~\eqref{eq:klein_zone_p0}. These constants give precisely Eqs.~\eqref{eq:sp_L} and \eqref{eq:sp_R}. The functions ${}^- \Psi$ and ${}^+ \Psi$ represent the exact in- and out-electron modes, whereas ${}_- \Psi$ and ${}_+ \Psi$ are the in- and out-positron modes, respectively~\cite{gavrilov_prd_2016}. The matrix connecting the electron and positron functions is diagonal with respect to $p_0$, $\mathbf{p}_\perp$, and $s$; for instance
\begin{equation}
\big ( {}_\zeta \Psi_{n,s}, {}^\kappa \Psi_{n',s'} \big ) = \delta_{s s'} \delta_{n n'} g ({}_\zeta | {}^\kappa )_{n}.
\label{eq:g_def}
\end{equation}
More precisely, $g$ is a flux overlap between the left-defined and right-defined complete sets of Dirac modes. The diagonality in $p_0$ and $\mathbf{p}_\perp$ follows from the trivial exponential factors and the continuum normalization. Direct calculations by means of Eqs.~\eqref{eq:Psi_Phi} and \eqref{eq:Phi_V} show that the $g$ coefficients are indeed independent of $s$ and can be evaluated as
\begin{equation}
g ({}_\zeta | {}^\kappa )_{n} = {}_\zeta \phi_n^{(2)*} (x){}^\kappa \phi_n^{(2)} (x) - {}_\zeta \phi_n^{(1)*} (x) {}^\kappa \phi_n^{(1)} (x).
\label{eq:g_phi12}
\end{equation}
One can straightforwardly verify that the $x$ derivative of the right-hand side vanishes. The analogous relation for the representation~\eqref{eq:Phi_w} reads
\begin{align}
g ({}_\zeta | {}^\kappa )_{n} &= {}_\zeta \psi_n^{(1)*} (x){}^\kappa \psi_n^{(2)} (x) + {}_\zeta \psi_n^{(2)*} (x) {}^\kappa \psi_n^{(1)} (x) \nonumber \\
{}&= {}_\zeta \psi_n^\dagger (x) \sigma_x {}^\kappa \psi_n (x),
\label{eq:g_psi12}
\end{align}
which can be derived directly from Eqs.~\eqref{eq:Psi_Phi} and \eqref{eq:Phi_w} or from Eq.~\eqref{eq:g_phi12} with the aid of the explicit correspondence~\eqref{eq:phi_psi_1}, \eqref{eq:phi_psi_2}.

Given Eqs.~\eqref{eq:sp_L}, \eqref{eq:sp_R}, and \eqref{eq:g_def}, we conclude that
\begin{align}
{}_\zeta \Psi_{n,s} &= g ({}^- | {}_\zeta )_{n} {}^- \Psi_{n,s} - g ({}^+ | {}_\zeta )_{n} {}^+ \Psi_{n,s}, \\
{}^\zeta \Psi_{n,s} &= g ({}_+ | {}^\zeta )_{n} {}_+ \Psi_{n,s} - g ({}_- | {}^\zeta )_{n} {}_- \Psi_{n,s},
\end{align}
where $g ({}^\zeta | {}_\kappa )_{n} = [g ({}_\kappa | {}^\zeta )_{n}]^*$. In terms of the scalar modes, the above relations read
\begin{align}
{}_{\zeta}\chi_n&=g({}^-|{}_{\zeta})_n {}^-\chi_n-g({}^+|{}_{\zeta})_n {}^+\chi_n,\label{eq:chi_decomposition_left}\\
{}^{\zeta}\chi_n&=g({}_+|{}^{\zeta})_n {}_+\chi_n-g({}_-|{}^{\zeta})_n {}_-\chi_n.\label{eq:chi_decomposition_right}
\end{align}
Taking flux products of the mode decompositions and using Eqs.~\eqref{eq:sp_L} and \eqref{eq:sp_R}, we obtain
\begin{align}
g({}_{\zeta}|{}^-)_n g({}^-|{}_{\kappa})_n - g({}_{\zeta}|{}^+)_n g({}^+|{}_{\kappa})_n &= \zeta \delta_{\zeta \kappa}, \label{eq:g_components_left}\\
g({}_-|{}^{\zeta})_n g({}^{\kappa}|{}_{-})_n - g({}_+|{}^{\zeta})_n g({}^{\kappa}|{}_{+})_n &= \zeta \delta_{\zeta \kappa}. \label{eq:g_components_right}
\end{align}
The relative signs follow from the opposite flux metrics of the left-defined and right-defined bases. Defining then
\begin{equation}
\mathsf g_n=\begin{pmatrix}g({}_+|{}^+)_n&g({}_+|{}^-)_n\\g({}_-|{}^+)_n&g({}_-|{}^-)_n\end{pmatrix},
\end{equation}
we can write
\begin{equation}
\mathsf g_n^\dagger\sigma_z\mathsf g_n = \mathsf g_n\sigma_z\mathsf g_n^\dagger=-\sigma_z.
\label{eq:g_pseudounitarity}
\end{equation}
In particular,
\begin{align}
|g({}_-|{}^+)_n|^2&=|g({}_+|{}^-)_n|^2=1+|g({}_+|{}^+)_n|^2 \nonumber \\
{}&=1+|g({}_-|{}^-)_n|^2.
\label{eq:g_moduli}
\end{align}
We next relate these connection coefficients to the mean number of created pairs and to the outgoing particle fluxes.

\subsection{Observable particle numbers and asymptotic fluxes}

We use the Klein-zone particle interpretation of Ref.~\cite{gavrilov_prd_2016}, Sec.~VII. The side on which the asymptote of a global mode is specified must not be identified with the region occupied by its physical particle: outgoing electrons propagate into the left asymptotic region, and outgoing positrons into the right one. We also emphasize that the in-vacuum and particle operators are fixed by canonical quantization, not by the indefinite flux product alone. The electron occupation is the coefficient of the diagonal kernel,
\begin{equation}
\langle0,\mathrm{in}|\widehat a_{n,s}^{\dagger}(\mathrm{out})\widehat a_{n',s'}(\mathrm{out})|0,\mathrm{in}\rangle=\delta_{ss'}\delta_{nn'}N_n,
\label{eq:occupation_kernel}
\end{equation}
with the same coefficient for positrons. The two Heisenberg-field expansions, after canceling their common normalization factor, give~\cite{gavrilov_prd_2016}
\begin{multline}
{}^-\Psi_{n,s}\widehat a_{n,s}(\mathrm{in})+{}_-\Psi_{n,s}\widehat b_{n,s}^\dagger(\mathrm{in}) \\
={}^+\Psi_{n,s}\widehat a_{n,s}(\mathrm{out})+{}_+\Psi_{n,s}\widehat b_{n,s}^\dagger(\mathrm{out}).
\label{eq:field_matching}
\end{multline}
Expanding both sides in ${}_+\Psi_{n,s}$ and ${}_-\Psi_{n,s}$ gives, in particular,
\begin{equation}
\widehat a_{n,s}(\mathrm{out})=\frac{g({}_-|{}^-)_n}{g({}_-|{}^+)_n} \, \widehat a_{n,s}(\mathrm{in})-\frac{1}{g({}_-|{}^+)_n} \, \widehat b_{n,s}^\dagger(\mathrm{in}).
\label{eq:electron_bogoliubov}
\end{equation}
Equation~\eqref{eq:g_moduli} ensures the canonical normalization of this transformation. The mean numbers of created electrons and positrons in each channel are equal:
\begin{equation}
N_n=|g({}_-|{}^+)_n|^{-2}=|g({}_+|{}^-)_n|^{-2},\qquad 0\leq N_n\leq1.
\label{eq:N_created}
\end{equation}
Here $N_n = N_{p_0, \mathbf{p}_\perp}$ is the finite coefficient of the continuum occupation kernel in Eq.~\eqref{eq:occupation_kernel}. Let $T$ be the observation interval, and take a rectangular transverse area $\mathcal S=L_yL_z$. The coincident-factor prescription then reads
\begin{equation}
\delta_{nn} = \frac{T\mathcal S}{(2\pi)^3}.
\label{eq:delta_channel}
\end{equation}
Equation~\eqref{eq:occupation_kernel} implies
\begin{align}
\langle0,\mathrm{in}|\widehat a_{n,s}^{\dagger}(\mathrm{out})\widehat a_{n,s}(\mathrm{out})|0,\mathrm{in}\rangle&=\delta_{nn} N_n,\label{eq:electron_diagonal_occupation}\\
\langle0,\mathrm{in}|\widehat b_{n,s}^{\dagger}(\mathrm{out})\widehat b_{n,s}(\mathrm{out})|0,\mathrm{in}\rangle&=\delta_{nn} N_n.\label{eq:positron_diagonal_occupation}
\end{align}
The regulated density of channels is $T\mathcal S/(2\pi)^3$, corresponding to a momentum--energy cell volume $(2\pi)^3/(T\mathcal S)$. Let $N$ denote the mean total number of created pairs. Each pair contributes one electron and one positron, so $N$ can be computed by tracing either occupation kernel over the Klein zone. In terms of the mean pair-production rate per unit transverse area, $\mathcal{R} \equiv N/(T\mathcal{S})$, we obtain
\begin{equation}
\mathcal{R} = \frac{2}{(2\pi)^3}\int\limits_{|\mathbf p_\perp|<|\mathbf p_\perp|_{\mathrm{max}}} \! d\mathbf p_\perp \int\limits_{U_\mathrm L+\pi_\perp}^{U_\mathrm R-\pi_\perp} \! dp_0 \, N_{p_0,\mathbf p_\perp}.
\label{eq:pair_rate}
\end{equation}
The factor $2$ counts the two spin channels. The differential rate is given by
\begin{equation}
\frac{d\mathcal R}{dp_0\,d\mathbf p_\perp}=\frac{2}{(2\pi)^3} \, N_{p_0, \mathbf{p}_\perp}.
\label{eq:differential_pair_rate}
\end{equation}

Each created pair supplies one outgoing electron on the left and one outgoing positron on the right. The magnitudes of the two number fluxes per unit area are therefore both $\mathcal R$, and their signed longitudinal components are
\begin{equation}
\mathcal F^{(e^-)}_x(x<x_\mathrm L)=-\mathcal R,\qquad \mathcal F^{(e^+)}_x(x>x_\mathrm R)=+\mathcal R.
\label{eq:number_fluxes}
\end{equation}
Multiplication by the charges $e<0$ and $-e>0$, respectively, gives the Cartesian longitudinal created-particle current $j_x=-e\mathcal R$ in either exterior region. There is no additional factor $2$ at a fixed exterior point, because the electron and positron beams occupy opposite sides.

For particle numbers per unit spatial volume, 
we use $n^{(e^-)}$ and $n^{(e^+)}$. Note that the outgoing longitudinal velocities are $-p_\mathrm L/\pi_0(x_\mathrm L)$ and $p_\mathrm R/|\pi_0(x_\mathrm R)|$. Dividing each spectral number flux by the magnitude of its longitudinal velocity yields
\begin{align}
\frac{dn^{(e^-)}}{dp_0\,d\mathbf p_\perp}&=\frac{2}{(2\pi)^3}\frac{\pi_0(x_\mathrm L)}{p_\mathrm L}N_{p_0, \mathbf{p}_\perp}, \label{eq:particle_densities_eminus} \\
\frac{dn^{(e^+)}}{dp_0\,d\mathbf p_\perp}&=\frac{2}{(2\pi)^3}\frac{|\pi_0(x_\mathrm R)|}{p_\mathrm R}N_{p_0, \mathbf{p}_\perp}.
\label{eq:particle_densities_eplus}
\end{align}
The physical transverse momenta of the electron and positron are $\mathbf p_\perp$ and $-\mathbf p_\perp$. The inverse longitudinal-speed factors also follow from $p_0=U_\mathrm L+\sqrt{p_\mathrm L^2+\pi_\perp^2}$ and $p_0=U_\mathrm R-\sqrt{p_\mathrm R^2+\pi_\perp^2}$, which give $|dp_{\mathrm{L/R}}/dp_0|=|\pi_0(x_{\mathrm{L/R}})|/p_{\mathrm{L/R}}$.


\section{Quantum kinetic equations}\label{sec:qke}

We now obtain a closed QKE system directly from Eq.~\eqref{eq:psi_eq}.

\subsection{Real bilinears and the closed evolution system}

For a two-component solution $\psi_n$ of Eq.~\eqref{eq:psi_eq}, introduce four real bilinears
\begin{align}
S_{n,0}(x)&=\psi_n^\dagger (x) \psi_n (x), \label{eq:S_def_0} \\
S_{n,a}(x)&=\psi_n^\dagger (x) \sigma_a \psi_n (x),\qquad a=x,y,z. \label{eq:S_def_a}
\end{align}
The subscript $a$ labels a Pauli matrix. In this particular basis, only $S_{n,x}=\Phi_{n,s}^\dagger\alpha_x\Phi_{n,s}$ is the longitudinal flux of the reduced mode, while $S_{n,0}=\Phi_{n,s}^\dagger\Phi_{n,s}$. We collect these quantities in the unnormalized mode matrix $\rho_n=\psi_n\psi_n^\dagger$, whose trace is $S_{n,0}$ rather than one (it is not a statistical density matrix or a physical particle density). Equations~\eqref{eq:S_def_0} and \eqref{eq:S_def_a} give
\begin{align}
\rho_n(x) &\equiv \psi_n (x) \psi^\dagger_n (x) \nonumber \\
{}&= \frac12 \big [ S_{n,0} (x)\mathbb I_2+S_{n,x} (x)\sigma_x \nonumber \\
{}&\quad+S_{n,y} (x)\sigma_y+S_{n,z} (x)\sigma_z\big].
\label{eq:psi_psidagger_S}
\end{align}
For any constant $2\times2$ matrix $Q$,
\begin{equation}
\frac{d}{dx}(\psi_n^\dagger Q\psi_n)=\psi_n^\dagger(K_n^\dagger Q+QK_n)\psi_n.
\end{equation}
Direct multiplication of the Pauli matrices gives
\begin{align}
K_n^\dagger+K_n&=-2\pi_\perp\sigma_y,\\
K_n^\dagger\sigma_x+\sigma_xK_n&=0,\\
K_n^\dagger\sigma_y+\sigma_yK_n&=-2\pi_\perp\mathbb I_2+2\pi_0\sigma_z,\\
K_n^\dagger\sigma_z+\sigma_zK_n &=-2\pi_0\sigma_y.
\end{align}
Consequently, the direct spatial QKEs are
\begin{align}
S_{n,0}'(x)&=-2\pi_\perp S_{n,y}(x),\label{eq:regular_QKE_0}\\
S_{n,y}'(x)&=-2\pi_\perp S_{n,0}(x)+2\pi_0(x)S_{n,z}(x),\label{eq:regular_QKE_y}\\
S_{n,z}'(x)&=-2\pi_0(x)S_{n,y}(x),\label{eq:regular_QKE_z}\\
S_{n,x}'(x)&=0.\label{eq:regular_QKE_x}
\end{align}
For a compact self-contained implementation of Eqs.~\eqref{eq:regular_QKE_0}--\eqref{eq:regular_QKE_x}, see Appendix~\ref{app:brief_instructions}, which repeats the system with all definitions, initial conditions, and the pair-number formula.

For the stationary mode~\eqref{eq:Psi_Phi}, the Dirac current $j^\mu_{n,s}=\overline{\Psi}_{n,s}\gamma^\mu\Psi_{n,s}$ depends only on $x$. Its longitudinal component is $j^x_{n,s}=(2\pi)^{-3}S_{n,x}$. Current conservation then gives $\partial_x j^x_{n,s}=0$, so only three real bilinears need to be propagated. Moreover, the bilinears satisfy
\begin{equation}
S_{n,0}^2-S_{n,y}^2-S_{n,z}^2=S_{n,x}^2,\qquad S_{n,0}\geq0.
\label{eq:S_invariant}
\end{equation}
The hyperbolic form is important: these are flux-adapted bilinears and need not lie between zero and one. The particle number is obtained only after the final projection. The coefficients contain neither $1/\sqrt{\pi_0^2-\pi_\perp^2}$ nor a division by $\pi_0$, so the system is regular at the turning points $\pi_0=\pm\pi_\perp$ and at $\pi_0=0$.

\subsection{Initial conditions}

To determine $N_n$ by integration from left to right, choose the solution ${}_-\psi_n$ corresponding to ${}_-\chi_n$. All bilinears in the rest of this section refer to this chosen mode, e.g., $\rho_n (x) = {}_- \psi_n (x) {}_-\psi^\dagger_n (x)$. The scalar initial data, following from Eq.~\eqref{eq:chi_asym_L}, are
\begin{align}
{}_-\chi_n(x_\mathrm L)&={}_-C_n,\qquad {}_-\chi_n'(x_\mathrm L)=-ip_\mathrm L\,{}_-C_n,\\
{}_-C_n&=\frac{1}{\sqrt{2p_\mathrm L[\pi_0(x_\mathrm L)+p_\mathrm L]}}.
\end{align}
Equations~\eqref{eq:psi_n_1_chi} and \eqref{eq:psi_n_2_chi} give the initial spinor
\begin{equation}
{}_-\psi_n(x_\mathrm L)=\frac{{}_-C_n}{\sqrt2}\begin{pmatrix}\pi_\perp+\pi_0(x_\mathrm L)+p_\mathrm L\\\pi_\perp-\pi_0(x_\mathrm L)-p_\mathrm L\end{pmatrix}.
\label{eq:psi_initial}
\end{equation}
The resulting bilinear initial conditions are
\begin{align}
S_{n,0}(x_\mathrm L)&=\frac{\pi_0(x_\mathrm L)}{p_\mathrm L}, \label{eq:S_initial_0} \\
S_{n,y}(x_\mathrm L)&=0, \label{eq:S_initial_y} \\
S_{n,z}(x_\mathrm L)&=\frac{\pi_\perp}{p_\mathrm L}, \label{eq:S_initial_z} \\
S_{n,x}(x_\mathrm L)&=-1. \label{eq:S_initial_x}
\end{align}
They satisfy Eq.~\eqref{eq:S_invariant}, and the derivatives vanish in the left field-free region. The choice of this auxiliary solution is a way of extracting the connection coefficient $g$; it does not mean that a positron is physically incident in the initial quantum state. The observable still refers to the in-vacuum through Eq.~\eqref{eq:N_created}. We note that, according to Eqs.~\eqref{eq:regular_QKE_x} and \eqref{eq:S_initial_x}, $S_{n,x} (x) = -1$ for all $x$.

\subsection{Right-endpoint projection and particle spectrum}

The right-defined solution ${}^+\psi_n$ has negative unit flux. According to Eqs.~\eqref{eq:psi_n_1_chi}, \eqref{eq:psi_n_2_chi}, and \eqref{eq:chi_asym_R}, its endpoint spinor is
\begin{align}
{}^+\psi_n(x_\mathrm R)&=\frac{{}^+C_n}{\sqrt2}\begin{pmatrix}\pi_\perp+\pi_0(x_\mathrm R)-p_\mathrm R\\\pi_\perp-\pi_0(x_\mathrm R)+p_\mathrm R\end{pmatrix}, \label{eq:right_spinor} \\
{}^+C_n&=\frac{1}{\sqrt{2p_\mathrm R[p_\mathrm R-\pi_0(x_\mathrm R)]}}.
\label{eq:right_spinor_C}
\end{align}
Following Eq.~\eqref{eq:g_psi12}, we calculate the flux overlap,
\begin{equation}
g({}_-|{}^+)_n={}_-\psi^\dagger_n(x_\mathrm R) \sigma_x {}^+\psi_n(x_\mathrm R).
\label{eq:g_endpoint}
\end{equation}
To express the squared flux overlap in terms of the bilinears, introduce the matrix
\begin{align}
\mathcal P_\mathrm R&\equiv\sigma_x{}^+\psi_n(x_\mathrm R) {}^+\psi^\dagger_n(x_\mathrm R) \sigma_x \nonumber \\
{}&=\frac12\left[-\frac{\pi_0(x_\mathrm R)}{p_\mathrm R}\mathbb I_2-\sigma_x+\frac{\pi_\perp}{p_\mathrm R}\sigma_z\right].
\label{eq:endpoint_matrix}
\end{align}
Here the channel label is suppressed in $\mathcal P_\mathrm R$. Its outer-product form makes it Hermitian, positive semidefinite, and of rank one in the ordinary Euclidean product. Its normalization must be retained when extracting the overlap (the distinction from a projector is detailed in Appendix~\ref{app:endpoint_matrices}). Hence, with Eqs.~\eqref{eq:g_endpoint} and \eqref{eq:endpoint_matrix},
\begin{equation}
|g({}_-|{}^+)_n|^2=\operatorname{Tr}[\rho_n(x_\mathrm R)\mathcal P_\mathrm R].
\label{eq:g_PR}
\end{equation}
Given the explicit relations~\eqref{eq:psi_psidagger_S}, \eqref{eq:endpoint_matrix}, and $S_{n,x}=-1$, we find
\begin{equation}
|g({}_-|{}^+)_n|^2 = \frac{p_\mathrm R-\pi_0(x_\mathrm R)S_{n,0}(x_\mathrm R)+\pi_\perp S_{n,z}(x_\mathrm R)}{2p_\mathrm R}.
\label{eq:g_from_S}
\end{equation}
The final occupation number is therefore
\begin{equation}
N_{p_0,\mathbf p_\perp} = \frac{2p_\mathrm R}{p_\mathrm R-\pi_0(x_\mathrm R)S_{p_0,\mathbf p_\perp,0}(x_\mathrm R)+\pi_\perp S_{p_0,\mathbf p_\perp,z}(x_\mathrm R)}.
\label{eq:N_from_QKE}
\end{equation}
The combination $-\pi_0(x_\mathrm R)S_{n,0}+\pi_\perp S_{n,z}$ is constant in the right field-free region, so extraction is independent of the chosen exterior endpoint. The invariant~\eqref{eq:S_invariant} and the unit-flux normalization imply $0\leq N_n\leq1$. The upper bound expresses the Pauli exclusion principle for each spin state in a given channel (Appendix~\ref{app:endpoint_matrices} derives this bound directly from the bilinears).

The calculation is therefore an initial-value problem. For each $n=(p_0,\mathbf p_\perp)$ in the open Klein zone, propagate the three real equations~\eqref{eq:regular_QKE_0}--\eqref{eq:regular_QKE_z} from the initial data~\eqref{eq:S_initial_0}--\eqref{eq:S_initial_z}, keep $S_{n,x}=-1$, and evaluate Eq.~\eqref{eq:N_from_QKE}. Equation~\eqref{eq:pair_rate} then gives the integrated pair rate.

A simultaneous shift $U(x)\mapsto U(x)+c$ and $p_0\mapsto p_0+c$, with a real constant $c$, leaves $\pi_0(x)$, $K_n(x)$, the endpoint momenta, and the Klein-zone inequalities unchanged. The full mode acquires only the common phase $\mathrm{e}^{-ict}$. Consequently, the occupation assigned to a shifted channel is unchanged, and the integrated rate is independent of the potential-energy origin.


\section{Coherent propagation, semiclassical tunneling, and local approximations} \label{sec:analytic_checks}

The exact QKE formulation admits two complementary kinds of approximation. The first approximates the spatial propagator for the prescribed background; exponential midpoint and Magnus propagation belong to this class, and their accuracy can be improved by spatial refinement. The second approximates the production process itself. Within this class, the semiclassical expansion and the field-gradient expansion are distinct: WKB retains the full potential profile in the leading tunneling action, whereas the LCFA uses a locally uniform-field crossing. Expanding the field dependence of the leading action connects these descriptions. The exact backgrounds below test both routes.

The common starting point for coherent propagation is the fundamental matrix of Eq.~\eqref{eq:psi_eq},
\begin{align}
\partial_{x_2}\mathsf F_n(x_2,x_1) &= K_n(x_2)\mathsf F_n(x_2,x_1), \label{eq:fundamental_matrix}\\
\mathsf F_n(x_1,x_1) &= \mathbb I_2. \label{eq:fundamental_matrix_init_cond}
\end{align}
Since $\operatorname{Tr}K_n=0$ and $K_n^\dagger\sigma_x+\sigma_xK_n=0$,
\begin{align}
\det\mathsf F_n(x_2,x_1) &= 1, \label{eq:fundamental_matrix_det}\\
\mathsf F_n^\dagger(x_2,x_1)\sigma_x\mathsf F_n(x_2,x_1) &= \sigma_x. \label{eq:fundamental_flux_metric}
\end{align}
The unnormalized mode matrix propagates according to
\begin{equation}
\rho_n(x_2)=\mathsf F_n(x_2,x_1)\rho_n(x_1)\mathsf F_n^\dagger(x_2,x_1).
\label{eq:fundamental_density}
\end{equation}
The asymptotic occupation is extracted from the final overlap as in Sec.~\ref{sec:qke}, independently of the method used to construct~$\mathsf{F}_n$.

\subsection{Exponential midpoint and Magnus propagation}
\label{sec:coherent_cells}

The constant-potential kernel is an exact solution for field-free intervals and an elementary building block for nonconstant profiles. On an interval of length $d$ with $\pi_0(x)=q$, $\mathsf F_n(d;q)=\exp[dK_n(q)]$. Since $K_n^2=(\pi_\perp^2-q^2)\mathbb I_2$,
\begin{align}
\mathsf F_n(d;q) &= \cos(kd)\mathbb I_2+\frac{\sin(kd)}{k}K_n, \label{eq:constant_propagating}\\
k&=\sqrt{q^2-\pi_\perp^2},\qquad q^2>\pi_\perp^2,\nonumber
\end{align}
and
\begin{align}
\mathsf F_n(d;q) &= \cosh(\kappa d)\mathbb I_2+\frac{\sinh(\kappa d)}{\kappa}K_n, \label{eq:constant_evanescent}\\
\kappa &= \sqrt{\pi_\perp^2-q^2},\qquad q^2<\pi_\perp^2.\nonumber
\end{align}
At $q^2=\pi_\perp^2$ the continuous limit is $\mathsf F_n(d;q)=\mathbb I_2+dK_n$. These expressions retain every power of $dK_n$; no small-$d$ assumption is needed when the potential is actually constant. Appendix~\ref{app:coherent_propagation} presents the equivalent propagator of the three real bilinears.

At a bounded potential jump $\Delta U=U(x_*+0)-U(x_*-0)$, the physical spinor is continuous. Equations~\eqref{eq:phi1} and \eqref{eq:chi_from_Phi} imply
\begin{align}
\chi_n(x_*+0) &= \chi_n(x_*-0), \label{eq:scalar_interface_1}\\
\chi_n'(x_*+0)-\chi_n'(x_*-0) &= -i\Delta U\chi_n(x_*). \label{eq:scalar_interface_2}
\end{align}
The derivative jump also follows from the scalar equation with $eE=-U'$. If $U$ is continuous and only its slope has a finite jump, both $\chi_n$ and $\chi_n'$ are continuous. No additional interface matrix is required in the fixed spinor basis.

For a nonconstant profile, partition the interval into $x_\mathrm L=\xi_0<\ldots<\xi_J=x_\mathrm R$, and set $d_j=\xi_{j+1}-\xi_j$ and $c_j=(\xi_{j+1}+\xi_j)/2$. Freezing $U$ at each midpoint gives the exponential midpoint approximation,
\begin{align}
\mathsf F_n^{(J)}&=\mathrm{e}^{d_{J-1}K_n(c_{J-1})}\dots\mathrm{e}^{d_0K_n(c_0)}, \label{eq:coherent_cell_product} \\
N_n^{(J)}&=\left\{\operatorname{Tr}\left[\mathsf F_n^{(J)}\rho_n(x_\mathrm L)\mathsf F_n^{(J)\dagger}\mathcal P_\mathrm R\right]\right\}^{-1}.
\end{align}
Each exponential in Eq.~\eqref{eq:coherent_cell_product} is evaluated exactly, but replacing $U(x)$ by its midpoint value is approximate. The earliest cell acts on the right, and the product preserves the determinant and flux identities. It retains phases and converges to the exact fundamental matrix as $\max_jd_j\to0$ for a bounded, piecewise smooth potential on a fixed interval, with discontinuities on cell boundaries.

The Magnus expansion organizes systematic improvements to this propagator~\cite{blanes_physrep_2009}. On an interval where its local series applies, write
\begin{align}
\mathsf F_n (x_2, x_1) &= \mathrm{e}^{\Omega_n (x_2, x_1)}, \label{eq:magnus_series_definition} \\
\Omega_n &= \Omega_{1,n}+\Omega_{2,n}+\dots,
\end{align}
with
\begin{align}
\Omega_{1,n}&=\int\limits_{x_1}^{x_2} \! dx \, K_n(x),\label{eq:magnus_first_term}\\
\Omega_{2,n}&=\frac12\int\limits_{x_1}^{x_2} \! dx \int\limits_{x_1}^{x} \! dy \, [K_n(x),K_n(y)].\label{eq:magnus_second_term}
\end{align}
Higher terms contain nested commutators. Retaining only $\Omega_{1,n}$ and evaluating its integral by midpoint quadrature gives the frozen-potential step. Thus midpoint and Magnus propagation are members of the same exponential framework.

For a smooth cell centered at $c$, direct ordered expansion gives
\begin{multline}
\mathsf F_n(c+d/2,c-d/2)-\mathrm{e}^{dK_n(c)}\\
=d^3\left \{ \frac{K_n''(c)}{24}-\frac{[K_n(c),K_n'(c)]}{12}\right \} + O(d^4),
\label{eq:midpoint_defect}
\end{multline}
where $[K_n,K_n']=-2\pi_\perp\pi_0'\sigma_z$. The cubic local defect gives second-order global convergence under the stated smoothness assumptions. Retaining the cubic term in the centered logarithm instead gives
\begin{equation}
\mathsf F_n^{[4]}(c+d/2,c-d/2)=\exp[\Omega_n^{[4]}(c,d)],
\label{eq:magnus_step}
\end{equation}
where
\begin{align}
\Omega_n^{[4]}(c,d)&=dK_n(c)+\frac{d^3K_n''(c)}{24}\nonumber\\
{}&\quad-\frac{d^3[K_n(c),K_n'(c)]}{12}\nonumber\\
&=i\left[d\pi_0(c)+\frac{d^3\pi_0''(c)}{24}\right]\sigma_x\nonumber\\
{}&\quad-d\pi_\perp\sigma_y+\frac{d^3\pi_\perp\pi_0'(c)}{6}\sigma_z.
\label{eq:magnus_exponent}
\end{align}
Appendix~\ref{app:coherent_propagation} derives global fourth-order convergence from a norm-stability estimate on a fixed interval. The truncated exponent is traceless and obeys $\Omega_n^{[4]\dagger}\sigma_x+\sigma_x\Omega_n^{[4]}=0$, so its exponential preserves both propagation identities~\eqref{eq:fundamental_matrix_det} and \eqref{eq:fundamental_flux_metric}.

Note that the $d^3$ correction in Eq.~\eqref{eq:magnus_exponent} does not vanish in the case of a constant electric field. Writing $\mathcal E=U'=-eE>0$, we have $\pi_0'=-\mathcal E$ and
\begin{equation}
\Omega_n^{[4]}=dK_n(c)-\frac{d^3\pi_\perp\mathcal E}{6}\sigma_z.
\label{eq:magnus_constant_field}
\end{equation}
This correction is nonzero because a constant field has a linear potential and noncommuting generators at different positions. It is not an LCFA gradient correction, which vanishes when the field derivatives vanish. Alternatively, approximating $U$ by a continuous piecewise-linear function and using the exact finite-field matrices of Sec.~\ref{sec:uniform_field} gives another coherent propagation scheme. Spatial refinement of either construction solves the original problem; a locally constant production formula requires a separate physical approximation as will be discussed below.

\subsection{Zero-width Klein step} \label{sec:sharp_step}

The abrupt step $U=U_\mathrm L$ for $x<0$ and $U=U_\mathrm R$ for $x>0$ tests the interface conditions without any finite propagation interval. In the fixed basis, the interface acts as the identity: $\mathsf F_n(0+0,0-0)=\mathbb I_2$. Thus the bilinears are continuous across the step by Eq.~\eqref{eq:fundamental_density}, in agreement with Eqs.~\eqref{eq:scalar_interface_1} and \eqref{eq:scalar_interface_2}. Introduce $\omega_\mathrm L=\pi_0(x_\mathrm L)>0$ and $\omega_\mathrm R=-\pi_0(x_\mathrm R)>0$, with $p_j^2=\omega_j^2-\pi_\perp^2$; the endpoints here denote one-sided asymptotic values. Substituting Eqs.~\eqref{eq:S_initial_0}--\eqref{eq:S_initial_z} into Eq.~\eqref{eq:N_from_QKE} gives
\begin{equation}
N_n^{\mathrm{step}}=\frac{2p_\mathrm Lp_\mathrm R}{p_\mathrm Lp_\mathrm R+\omega_\mathrm L\omega_\mathrm R+\pi_\perp^2}.
\label{eq:sharp_step_spectrum}
\end{equation}
Direct contraction of the endpoint spinors gives the same result. Since $\omega_\mathrm L+\omega_\mathrm R=\mathbb U$, it is equivalent to
\begin{equation}
N_n^{\mathrm{step}}=\frac{4p_\mathrm Lp_\mathrm R}{\mathbb U^2-(p_\mathrm L-p_\mathrm R)^2},
\label{eq:sharp_step_GG_form}
\end{equation}
which reproduces the fermionic Klein-step result of Ref.~\cite{gavrilov_prd_2016}, Sec.~IX C, Eq.~(9.26). At the central energy,
\begin{equation}
\left.N_n^{\mathrm{step}}\right|_{p_0=(U_\mathrm L+U_\mathrm R)/2}=1-\frac{4\pi_\perp^2}{\mathbb U^2},
\label{eq:sharp_step_midpoint}
\end{equation}
for $2\pi_\perp<\mathbb U$, in agreement with Eq.~(9.27) of that reference. This agreement checks the bilinear normalization and reciprocal extraction. The occupation vanishes when either endpoint momentum tends to zero and the central value approaches unity as $\mathbb U/\pi_\perp\to\infty$.

\subsection{Uniform electric field of finite extent}
\label{sec:uniform_field}

While the sharp step isolates interface matching, the complementary linear-potential segment tests propagation through a finite region with nonzero electric field,
\begin{equation}
U(x)=\begin{cases}U_\mathrm L,&x\leq x_\mathrm L,\\ U_\mathrm L+\mathcal E(x-x_\mathrm L),&x_\mathrm L<x<x_\mathrm R,\\ U_\mathrm R,&x\geq x_\mathrm R,\end{cases}
\label{eq:uniform_field_profile}
\end{equation}
where $L=x_\mathrm R-x_\mathrm L$ and $\mathcal E=\mathbb U/L=-eE>0$. This is the exact finite capacitor-field background of Ref.~\cite{gavrilov_prd_2016_2}. Inside it, Eq.~\eqref{eq:chi_eq} becomes
\begin{equation}
\chi_n''(x)+[\pi_0^2(x)-\pi_\perp^2+i\mathcal E]\chi_n(x)=0.
\label{eq:uniform_field_scalar}
\end{equation}
The substitution $z=(1-i)\pi_0/\sqrt{\mathcal E}$ and $\nu=-1-i\pi_\perp^2/(2\mathcal E)$ gives the Weber equation. Appendix~\ref{app:uniform_basis} supplies two independent solutions $f_{1,n},f_{2,n}$. Their reconstructed spinor matrix is
\begin{equation}
\mathsf L_n(x)=\frac{1}{\sqrt2}\begin{pmatrix}\pi_\perp+\pi_0(x)&i\\ \pi_\perp-\pi_0(x)&-i\end{pmatrix}\begin{pmatrix}f_{1,n}(x)&f_{2,n}(x)\\ f_{1,n}'(x)&f_{2,n}'(x)\end{pmatrix}.
\label{eq:uniform_spinor_basis}
\end{equation}
Direct differentiation gives $\mathsf L_n'=K_n\mathsf L_n$, and its nonzero determinant follows from Eq.~\eqref{eq:uniform_basis_wronskian_det}. Hence
\begin{equation}
\mathsf F_n(x_\mathrm R,x_\mathrm L)=\mathsf L_n(x_\mathrm R)\mathsf L_n^{-1}(x_\mathrm L),
\label{eq:uniform_exact_transfer}
\end{equation}
which satisfies Eqs.~\eqref{eq:fundamental_matrix} and \eqref{eq:fundamental_matrix_init_cond}. Inserting this solution into the flux overlap gives
\begin{equation}
N_n^{\mathrm{uni}}=\left|{}_-\psi_n^\dagger(x_\mathrm L)\mathsf F_n^\dagger(x_\mathrm R,x_\mathrm L)\sigma_x{}^+\psi_n(x_\mathrm R)\right|^{-2}.
\label{eq:uniform_exact_spectrum}
\end{equation}
The endpoint spinors are those of Eqs.~\eqref{eq:psi_initial} and \eqref{eq:right_spinor}. The columns of $\mathsf L_n$ need no individual flux normalization: a constant invertible change of columns cancels in Eq.~\eqref{eq:uniform_exact_transfer}. This construction is both a finite-width benchmark and a building block for coherent piecewise-linear propagation.

\subsection{Semiclassical tunneling in the full potential}
\label{sec:full_profile_wkb}

We now turn from approximating the exact propagator to approximating the production process. In the Wentzel--Kramers--Brillouin (WKB) treatment, the leading eikonal momenta obey $p_x^2(x)=\pi_0^2(x)-\pi_\perp^2$. For a smooth monotonic step and a channel with two simple turning points,
\begin{equation}
U(x_-)=p_0-\pi_\perp,\qquad U(x_+)=p_0+\pi_\perp.
\label{eq:wkb_turning_points}
\end{equation}
The leading tunneling action is
\begin{align}
B_n^{\mathrm{WKB}}&=2\int\limits_{x_-}^{x_+} \! dx \, \sqrt{\pi_\perp^2-\pi_0^2(x)}\nonumber\\
&=2\int\limits_{-\pi_\perp}^{\pi_\perp} \! dq \, \frac{\sqrt{\pi_\perp^2-q^2}}{\mathcal E(x(p_0-q))},
\label{eq:spatial_action}
\end{align}
where $\mathcal E(x)=U'(x)=-eE(x)$ and $x(U)$ is the inverse potential; the second form assumes $\mathcal E>0$ on the interval. The full prescribed profile enters this integral. We denote the leading-exponential contribution by
\begin{equation}
N_n^{\mathrm{WKB}}\equiv\exp ( -B_n^{\mathrm{WKB}}).
\label{eq:wkb_spectrum_definition}
\end{equation}
This estimate retains only the leading tunneling exponential and sets the prefactor to unity. Determining the prefactor requires matching the mode solutions across the turning points and to the asymptotic states.

\subsection{Locally constant field limit and action corrections}
\label{sec:spatial_lcfa}

The LCFA replaces the production process by a normalized uniform-field crossing. For a channel with a unique nonzero-slope crossing, use the local tangent
\begin{align}
U(x_0)&=p_0,\qquad \mathcal E_*\equiv U'(x_0)>0, \\
U(x)&\simeq p_0+\mathcal E_*(x-x_0).
\label{eq:lcfa_linearization}
\end{align}
This freezes the external field, and Eq.~\eqref{eq:chi_eq} reduces to
\begin{equation}
\chi_n''+[\mathcal E_*^2(x-x_0)^2-\pi_\perp^2+i\mathcal E_*]\chi_n=0,
\label{eq:lcfa_local_weber}
\end{equation}
the Weber problem of Sec.~\ref{sec:uniform_field}. When the relevant formation region lies within a nearly uniform field and is separated from the asymptotic channel edges, its unit-flux crossing gives~\cite{gavrilov_prd_2016_2,gavrilov_prd_2019}
\begin{equation}
N_n^{\mathrm{LCFA}}=\exp\left[-\frac{\pi\pi_\perp^2}{\mathcal E(x_0)}\right]
\label{eq:spatial_lcfa_spectrum}
\end{equation}
for $U_\mathrm L+\pi_\perp<p_0<U_\mathrm R-\pi_\perp$ (it is assigned zero outside this domain). A zero-slope crossing requires a separate treatment. The local constant-field input is nonperturbative in field strength and can apply to slowly varying strong fields, not only to exponentially suppressed production~\cite{gavrilov_prd_2019}. We emphasize that agreement with the WKB exponent in a linear potential does not make the two approximations identical or uniformly order their accuracy.

In the linearized potential, the turning points are $x_\pm=x_0\pm\pi_\perp/\mathcal E_*$. Consequently,
\begin{equation}
2\int\limits_{x_-}^{x_+} \! dx \, \sqrt{\pi_\perp^2-\mathcal E_*^2(x-x_0)^2}=\frac{\pi\pi_\perp^2}{\mathcal E_*}.
\label{eq:lcfa_local_action}
\end{equation}
Thus the LCFA exponent is the locally uniform limit of the full-profile leading WKB action; the normalized uniform-field solution fixes the prefactor as well. Refining the cell product~\eqref{eq:coherent_cell_product} instead recovers the exact evolution for the original field. It does not produce the LCFA unless the independent approximation~\eqref{eq:lcfa_linearization} is subsequently made. In particular, an isolated linear cell becomes subcritical as $\mathcal E_*d\to0$, although a coherent sequence can represent a supercritical step.

A second, independent expansion recovers part of the field variation in the leading action. Expand $r(U)=1/\mathcal E(x(U))$ in Eq.~\eqref{eq:spatial_action} about $U=p_0$. The odd term integrates to zero, and the first two surviving terms are
\begin{align}
B_n^{\mathrm{WKB}}&=B_{0,n}+\delta B_n+\dots,\label{eq:action_gradient_expansion}\\
B_{0,n}&=\frac{\pi\pi_\perp^2}{\mathcal E_*},\\
\delta B_n&=\frac{\pi\pi_\perp^4}{8}\left(\frac{3\mathcal E_*'^2}{\mathcal E_*^5}-\frac{\mathcal E_*''}{\mathcal E_*^4}\right),
\end{align}
where $\mathcal E_*^{(j)}=[d^j\mathcal E/dx^j]_{x=x_0}$. The associated action-improved estimate is
\begin{equation}
N_n^{\mathrm{act}}\equiv\exp(-B_{0,n}-\delta B_n).
\label{eq:action_improved_spectrum}
\end{equation}
Both $B_{0,n}$ and $\delta B_n$ belong to the same leading semiclassical action. Adding $\delta B_n$ does not compute the next WKB order of the full connection coefficient. We therefore call it a field-gradient correction to the leading tunneling action, not a complete derivative correction to the exact spectrum. It is also distinct from the derivative expansion of the QED effective action, whose imaginary part determines vacuum persistence rather than a specified channel occupation; see, for example, the temporal-field discussion in Ref.~\cite{gavrilov_prd_2017}, Sec.~III A.

The relative action correction is
\begin{equation}
\frac{\delta B_n}{B_{0,n}}=\frac18\left[3\left(\frac{\pi_\perp\mathcal E_*'}{\mathcal E_*^2}\right)^2-\frac{\pi_\perp^2\mathcal E_*''}{\mathcal E_*^3}\right].
\label{eq:action_fractional_correction}
\end{equation}
Small field variation over the tunneling interval can make this fraction small while the absolute correction remains appreciable for $B_{0,n}\gg1$. After $\delta B_n$ has been retained in Eq.~\eqref{eq:action_improved_spectrum}, it is the remaining action error and the logarithmic correction from omitted matching factors that must be small. The Sauter-step example below separates these errors exactly.

Finally, the spectral and integrated LCFA prescriptions should be distinguished. Substitution of Eq.~\eqref{eq:spatial_lcfa_spectrum} into Eq.~\eqref{eq:pair_rate}, retaining the actual Klein domain, defines $\mathcal R^{\mathrm{LCFA,K}}$. With $dp_0=\mathcal E(x_0)dx_0$, the transverse integration gives
\begin{align}
\mathcal R^{\mathrm{LCFA,K}}&=\frac{1}{4\pi^3}\int\limits_{b(x)>m} \! dx \, \mathcal E(x)^2\bigg\{\exp\bigg[-\frac{\pi m^2}{\mathcal E(x)}\bigg]\nonumber\\
{}&\quad-\exp\bigg[-\frac{\pi b(x)^2}{\mathcal E(x)}\bigg]\bigg\}, \label{eq:lcfa_restricted_rate} \\
b(x)&=\min\{U(x)-U_\mathrm L,U_\mathrm R-U(x)\}.
\end{align}
Equation~\eqref{eq:lcfa_restricted_rate} retains the exact Klein-zone boundaries and therefore yields zero below the global production threshold. For a sufficiently broad field, extending the transverse-energy integral to infinity and including crossings throughout the field region gives the bulk LCFA expression~\cite{gavrilov_prd_2019},
\begin{equation}
\mathcal R^{\mathrm{LCFA,bulk}}=\frac{1}{4\pi^3}\int\limits_{-\infty}^{\infty} \! dx \, \mathcal E(x)^2\exp\left[-\frac{\pi m^2}{\mathcal E(x)}\right].
\label{eq:lcfa_bulk_rate}
\end{equation}
The integrand is zero by continuity where the field vanishes. The bulk expression does not impose the global work threshold and cannot be applied to a narrow subcritical step. The integrated accuracy is a separate question from relative accuracy in every channel (in time-dependent backgrounds, this difference is discussed, e.g., in Ref.~\cite{sevostyanov_prd_2021}).

\subsection{Spatial Sauter benchmark and spectral validity criterion} \label{sec:sauter_lcfa}

The spatial Sauter step provides one common reference for all the approximations just introduced:
\begin{equation}
U(x)=U_\mathrm c+U_0\tanh(x/L_\mathrm S),
\label{eq:sauter_profile}
\end{equation}
where
\begin{equation}
U_\mathrm c=\frac{U_\mathrm L+U_\mathrm R}{2},\qquad U_0=\frac{\mathbb U}{2}.
\end{equation}
In this case,
\begin{equation}
\mathcal E(x)=\mathcal E_0\operatorname{sech}^2(x/L_\mathrm S),\qquad \mathcal E_0=\frac{U_0}{L_\mathrm S}.
\end{equation}
For this reference, the assumption of an exactly field-free exterior beyond finite endpoints is replaced by asymptotically constant potentials at $x\to\pm\infty$.

Introduce
\begin{align}
u_n&=\frac{p_0-U_\mathrm c}{U_0},\qquad \gamma_n=\frac{\pi_\perp}{U_0}, \label{eq:sauter_param_u_gamma}\\
\Lambda&=U_0L_\mathrm S=\mathcal E_0L_\mathrm S^2,\label{eq:sauter_param_Lambda}\\
a_n&=L_\mathrm S p_\mathrm L=\Lambda\sqrt{(1+u_n)^2-\gamma_n^2}, \label{eq:sauter_param_a} \\
b_n&=L_\mathrm S p_\mathrm R=\Lambda\sqrt{(1-u_n)^2-\gamma_n^2}, \label{eq:sauter_param_b} \\
d_{\pm,n}&=\Lambda\pm\frac{a_n-b_n}{2}. \label{eq:sauter_param_d}
\end{align}
The open Klein zone is $|u_n|+\gamma_n<1$. The exact spinor occupation~\cite{gavrilov_prd_2016}, rederived with the present scalar normalization in Appendix~\ref{app:sauter_connection}, reads
\begin{equation}
N_n^{\mathrm S}=\frac{\sinh(\pi a_n)\sinh(\pi b_n)}{\sinh(\pi d_{+,n})\sinh(\pi d_{-,n})}.
\label{eq:sauter_exact_spectrum}
\end{equation}
Its $L_\mathrm S\to0$ limit at fixed $U_0$ reproduces Eq.~\eqref{eq:sharp_step_spectrum}. At finite width, it factors exactly as
\begin{align}
N_n^{\mathrm S}&=\mathrm{e}^{-B_n}\mathcal B_n, \\
B_n&=\pi(2\Lambda-a_n-b_n),\label{eq:sauter_exact_factorization}\\
\mathcal B_n&=\frac{(1-\mathrm{e}^{-2\pi a_n})(1-\mathrm{e}^{-2\pi b_n})}{(1-\mathrm{e}^{-2\pi d_{+,n}})(1-\mathrm{e}^{-2\pi d_{-,n}})}.\label{eq:sauter_boundary_factor}
\end{align}
In the open zone
\begin{equation}
d_{+,n}-a_n=d_{-,n}-b_n=\Lambda-(a_n+b_n)/2>0,
\end{equation}
so $0<\mathcal B_n<1$. This exact factor contains information beyond the leading tunneling exponent and tends to one when both endpoint arguments $a_n$ and $b_n$ are large.

The full-profile WKB action can be evaluated without a field-gradient expansion. Writing $\omega_\mathrm L=U_0(1+u_n)$ and $\omega_\mathrm R=U_0(1-u_n)$, the inverse force in Eq.~\eqref{eq:spatial_action} satisfies
\begin{equation}
\frac{1}{\mathcal E(x(p_0-q))}=\frac{L_\mathrm S}{2}\left(\frac{1}{\omega_\mathrm L-q}+\frac{1}{\omega_\mathrm R+q}\right).
\label{eq:sauter_action_partial_fractions}
\end{equation}
For $\omega>\pi_\perp$, direct integration gives
\begin{equation}
\int\limits_{-\pi_\perp}^{\pi_\perp} \! dq \, \frac{\sqrt{\pi_\perp^2-q^2}}{\omega-q}=\pi\left(\omega-\sqrt{\omega^2-\pi_\perp^2}\right).
\label{eq:sauter_action_integral}
\end{equation}
Therefore
\begin{equation}
B_n^{\mathrm{WKB}}=\pi L_\mathrm S(\omega_\mathrm L+\omega_\mathrm R-p_\mathrm L-p_\mathrm R)=B_n.
\label{eq:sauter_full_wkb_action}
\end{equation}
Thus the leading action coincides with the exponent in this exact Sauter factorization for every open channel. The leading-exponential estimate $N_n^{\mathrm{WKB}}$ still omits $\mathcal B_n$ and is not the exact occupation.

At the crossing $U(x_0) = p_0$, we have $\tanh(x_0/L_\mathrm S)=u_n$ and the LCFA action is $B_{0,n}=\pi\Lambda\gamma_n^2/(1-u_n^2)$. Expanding the full-profile action yields
\begin{align}
B_n &= \frac{\pi\Lambda\gamma_n^2}{1-u_n^2}+\frac{\pi\Lambda\gamma_n^4(1+3u_n^2)}{4(1-u_n^2)^3} \nonumber \\
{}&\quad+\frac{\pi\Lambda\gamma_n^6(1+10u_n^2+5u_n^4)}{8(1-u_n^2)^5} + \dots.
\label{eq:sauter_action_expansion}
\end{align}
A low-order truncation is controlled in the regime $\gamma_n/(1-|u_n|)\ll1$. The second displayed term equals $\delta B_n$ from Eq.~\eqref{eq:action_gradient_expansion}. WKB with the full action retains all the square-root profile dependence; the LCFA retains its first term, and $N_n^{\mathrm{act}}$ retains the first two [Eq.~\eqref{eq:action_improved_spectrum}]. Their errors can now be separated exactly:
\begin{align}
\ln\frac{N_n^{\mathrm{WKB}}}{N_n^{\mathrm S}}&=-\ln\mathcal B_n,\label{eq:sauter_wkb_log_ratio}\\
\ln\frac{N_n^{\mathrm{LCFA}}}{N_n^{\mathrm S}}&=B_n-\frac{\pi\Lambda\gamma_n^2}{1-u_n^2}-\ln\mathcal B_n,\label{eq:sauter_lcfa_log_ratio}\\
\ln\frac{N_n^{\mathrm{act}}}{N_n^{\mathrm S}}&=B_n-B_{0,n}-\delta B_n-\ln\mathcal B_n.\label{eq:sauter_action_log_ratio}
\end{align}
For the Sauter step, the entire logarithmic error of the full-action WKB estimate is $-\ln\mathcal B_n$. The LCFA and the action-improved estimate have an additional error from truncating $B_n$ after its first and second terms, respectively. The LCFA overestimates the exact Sauter spectrum: $\mathcal B_n<1$ and $B_n\geq B_{0,n}$, the latter following from $1-\sqrt{1-z}\geq z/2$. Earlier spatial Sauter comparisons are discussed in Ref.~\cite{chervyakov_ppn_2018}.

For the central channel $p_0=U_\mathrm c$, we have $u_n=0$, so the crossing $U(x_0)=p_0$ occurs at the field maximum, $x_0=0$. With $r_n=\sqrt{1-\gamma_n^2}$, the full action, its local approximation, the first correction, and the exact matching factor take the following forms:
\begin{align}
B_n^{\mathrm{WKB}}&=2\pi\Lambda(1-r_n), \\
B_{0,n}&=\pi\Lambda\gamma_n^2, \\
\delta B_n&=\frac{\pi\Lambda\gamma_n^4}{4},\\
\mathcal B_n\big|_{u_n=0}&=\left(\frac{1-\mathrm{e}^{-2\pi\Lambda r_n}}{1-\mathrm{e}^{-2\pi\Lambda}}\right)^2.\label{eq:sauter_central_boundary}
\end{align}
Consequently,
\begin{align}
\ln\frac{N_n^{\mathrm{LCFA}}}{N_n^{\mathrm S}}&=\pi\Lambda(1-r_n)^2+2\ln\frac{1-\mathrm{e}^{-2\pi\Lambda}}{1-\mathrm{e}^{-2\pi\Lambda r_n}},\label{eq:sauter_midpoint_ratio}\\
\ln\frac{N_n^{\mathrm{act}}}{N_n^{\mathrm S}}&=\frac{\pi\Lambda}{4}(1-r_n)^3(3+r_n) \nonumber \\
{}&\quad+2\ln\frac{1-\mathrm{e}^{-2\pi\Lambda}}{1-\mathrm{e}^{-2\pi\Lambda r_n}}.\label{eq:sauter_midpoint_action_ratio}
\end{align}
For the LCFA, a sufficient central asymptotic regime for small relative error is
\begin{equation}
\Lambda\gg1,\qquad \gamma_n\ll1,\qquad \Lambda\gamma_n^4 \ll 1,
\label{eq:sauter_midpoint_criterion}
\end{equation}
with
\begin{equation}
\ln\frac{N_n^{\mathrm{LCFA}}}{N_n^{\mathrm S}}=\frac{\pi\pi_\perp^4}{4\mathcal E_0^3L_\mathrm S^2} \, \big [1+O(\gamma_n^2)\big]+O(\mathrm{e}^{-2\pi\Lambda r_n}).
\label{eq:sauter_midpoint_asymptotic}
\end{equation}
The exponent-accuracy condition $\Lambda\gamma_n^4 \ll 1$, i.e. $\mathcal E_0^{3/2}L_\mathrm S\gg\pi_\perp^2$, supplements, rather than replaces, the other conditions. It reproduces the spatial Sauter criterion discussed in Appendix~A of Ref.~\cite{tkachev_pra_2025}. It is stronger than $\gamma_n\ll1$ when $\mathcal E_0\ll\pi_\perp^2$. The same scale combination appears in the temporal analysis of Ref.~\cite{aleksandrov_prd_2019}, with the opposite sign of the LCFA discrepancy.

For the action-improved estimate, the remaining central action error instead starts at sixth order:
\begin{equation}
\ln\frac{N_n^{\mathrm{act}}}{N_n^{\mathrm S}}=\frac{\pi\Lambda\gamma_n^6}{8} \,\big[1+O(\gamma_n^2)\big]+O(\mathrm{e}^{-2\pi\Lambda r_n}).
\label{eq:sauter_action_improved_asymptotic}
\end{equation}
Thus $\Lambda\gg1$, $\gamma_n\ll1$, and $\Lambda\gamma_n^6\ll1$ are sufficient for the action-improved estimate to have a small relative error in the central channel. The full-profile leading WKB estimate has no action-truncation error in this example; its relative accuracy is controlled directly by $-\ln\mathcal B_n$. For other backgrounds, the semiclassical corrections must be assessed separately.

Away from the center, sufficient LCFA conditions are $\min(a_n,b_n)\gg1$, $\gamma_n/(1-|u_n|)\ll1$, and a small absolute quartic term in Eq.~\eqref{eq:sauter_action_expansion}. All three action-based estimates become less accurate near the boundaries of the Klein zone. As either asymptotic momentum approaches zero, the exact Sauter occupation vanishes due to the matching factor $\mathcal B_n$, which is absent from these approximations. Their relative errors can therefore become large near the thresholds, although such channels may contribute little to the integrated pair-production rate. By contrast, coherent propagation methods approximate the complete Dirac evolution, including the matching effects neglected by the action-based estimates. Their numerical accuracy can be systematically improved through spatial refinement.


\section{Numerical results} \label{sec:numerical_strategy}

In this section, we solve the spatial QKEs numerically and compare the resulting channel occupations and integrated rates with the WKB, LCFA, and action-improved estimates. We employ the Sauter step and a compact polynomial profile.

\subsection{Profiles and numerical checks}

In addition to the uniform and Sauter references, we consider a polynomial potential step with an electric field of finite support,
\begin{equation}
U(x)=\begin{cases}U_\mathrm L,&r\leq0,\\ U_\mathrm L+\mathbb U f(r),&0<r<1,\\ U_\mathrm R,&r\geq1,\end{cases}
\label{eq:field_polynomial}
\end{equation}
where
\begin{align}
r&=\frac{x-x_\mathrm L}{L}, \\
f(r)&=10r^3-15r^4+6r^5. \label{eq:smooth_compact_profile}
\end{align}
Here $L=x_\mathrm R-x_\mathrm L>0$. Since $f'(r)=30r^2(1-r)^2>0$ for $0<r<1$ and $\mathbb U>0$, the potential is strictly increasing on the interaction interval and constant outside it. Moreover, $f'$ and $f''$ vanish at both endpoints, so the extended potential is $C^2$ and the electric field is $C^1$. In the interior,
\begin{equation}
E(x)=-\frac{30\mathbb{U}}{eL} \, r^2(1-r)^2.
\label{eq:smooth_compact_field}
\end{equation}
At the same potential drop $\mathbb U$ and width $L$, the polynomial and uniform steps have the same open channels. The polynomial field reaches its maximum at $r=1/2$, where its magnitude is $15/8$ times that of the uniform field. Matching the peak fields at the same width therefore requires different potential drops.

For every profile considered here, the evolution depends on $\mathbf p_\perp$ only through $\pi_\perp$. The following channel measure and bounds are therefore not specific to the polynomial example. Performing the azimuthal integration in Eq.~\eqref{eq:pair_rate} gives
\begin{equation}
\mathcal R=\frac{1}{2\pi^2}\int\limits_{m}^{\mathbb U/2} \! d\pi_\perp \,\pi_\perp\int\limits_{U_\mathrm L+\pi_\perp}^{U_\mathrm R-\pi_\perp} \! dp_0 \,N_{p_0,\pi_\perp},
\label{eq:radial_pair_rate}
\end{equation}
where the occupation is the same $N_{p_0,\mathbf p_\perp}$. With $\Delta=\mathbb U/m > 2$, $\ell=mL$, $\mu=\pi_\perp/m$, and $\varepsilon=[p_0-(U_\mathrm L+U_\mathrm R)/2]/m$,
\begin{equation}
\frac{\mathcal R}{m^3}=\frac{1}{2\pi^2}\int\limits_{1}^{\Delta/2} \! d\mu \,\mu\int\limits_{-\Delta/2+\mu}^{\Delta/2-\mu} \! d\varepsilon \,N(\varepsilon,\mu;\Delta,\ell).
\label{eq:dimensionless_pair_rate}
\end{equation}
For a specified profile family, $N(\varepsilon,\mu;\Delta,\ell)$ is the dimensionless one-spin occupation $N_{p_0,\pi_\perp}$ at $p_0=U_\mathrm c+m\varepsilon$, $\pi_\perp=m\mu$, $\mathbb U=m\Delta$, and $L=\ell/m$, where $U_\mathrm c=(U_\mathrm L+U_\mathrm R)/2$. The measure already includes the factor of two for spin. For the Sauter profile, $\ell_{\mathrm S}=mL_{\mathrm S}$ replaces the compact width parameter. The superscripts $\mathrm S$, $\mathrm{uni}$, and $\mathrm{poly}$ identify the profile used to evaluate the rate in Eq.~\eqref{eq:dimensionless_pair_rate}. We define the peak force by $\mathcal E_{\mathrm{peak}}=\max_x U'(x)$, with $\mathcal E=U'=-eE$. When $\Delta\leq2$, the open Klein zone is empty and the stationary pair rate vanishes.

Replacing $N_{p_0,\pi_\perp}$ by its upper bound of unity in Eq.~\eqref{eq:radial_pair_rate} and integrating over the allowed energy interval provides a useful profile-independent bound that reads
\begin{align}
\mathcal{R} \leq \mathcal R_\mathrm{max}&=\frac{1}{2\pi^2}\int\limits_{m}^{\mathbb U/2} \! d\pi_\perp \, \pi_\perp(\mathbb U-2\pi_\perp)\nonumber\\
&=\frac{(\mathbb U-2m)^2(\mathbb U+4m)}{48\pi^2}
\label{eq:pauli_phase_volume}
\end{align}
for $\mathbb U>2m$.

The QKEs were integrated numerically and checked against independent complex-spinor propagation and uniform-field and Sauter solutions. Spatial refinement gave second-order convergence for exponential midpoint propagation and fourth-order convergence for the Magnus step~\eqref{eq:magnus_step}. We checked that refining the numerical calculations had no visible effect on the plotted curves.

\begin{figure}[t]
\centering
\includegraphics[width=0.98\columnwidth]{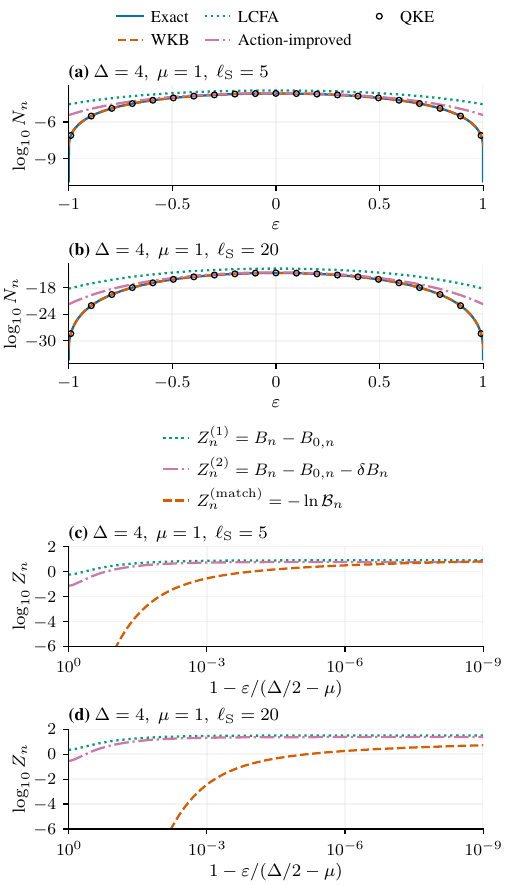}
\caption{Sauter spectra and error contributions at $\Delta=4$ and $\mu=1$. Panels (a) and (b) show $\log_{10}N_n$ versus $\varepsilon$ for $\ell_{\mathrm S}=5$ and $20$, respectively. The curves show the exact spectrum~\eqref{eq:sauter_exact_spectrum} and the WKB~\eqref{eq:wkb_spectrum_definition}, LCFA~\eqref{eq:spatial_lcfa_spectrum}, and action-improved~\eqref{eq:action_improved_spectrum} estimates. Circles denote independent QKE results from Eq.~\eqref{eq:N_from_QKE}. Panels~(c) and (d) show $\log_{10}Z_n$ for the three error contributions defined in Eqs.~\eqref{eq:numerical_Z_contributions_1}--\eqref{eq:numerical_Z_contributions_3}, at the same respective widths. The horizontal coordinate in these panels is $1-\varepsilon/(\Delta/2-\mu)=1-\varepsilon$. It decreases from left to right, from the central energy ($\varepsilon=0$) toward the upper edge of the Klein zone ($\varepsilon=1$).}
\label{fig:sauter_approximations}
\end{figure}

\subsection{Spectral and integrated accuracy of semiclassical and local estimates}
\label{sec:lcfa_results}

We denote the numerical occupation extracted with Eq.~\eqref{eq:N_from_QKE} by $N_n^{\mathrm{QKE}}$. The abbreviation $N_n^{\mathrm{approx}}$ denotes one of $N_n^{\mathrm{WKB}}$, $N_n^{\mathrm{LCFA}}$, and $N_n^{\mathrm{act}}$ in Eqs.~\eqref{eq:wkb_spectrum_definition}, \eqref{eq:spatial_lcfa_spectrum}, and \eqref{eq:action_improved_spectrum}. To separate the Sauter errors, define the dimensionless positive contributions
\begin{align}
Z_n^{(1)}&=B_n-B_{0,n}, \label{eq:numerical_Z_contributions_1} \\
Z_n^{(2)}&=B_n-B_{0,n}-\delta B_n, \label{eq:numerical_Z_contributions_2} \\
Z_n^{(\mathrm{match})}&=-\ln\mathcal B_n.
\label{eq:numerical_Z_contributions_3}
\end{align}
Equations~\eqref{eq:sauter_wkb_log_ratio}--\eqref{eq:sauter_action_log_ratio} give the WKB, LCFA, and action-improved logarithmic discrepancies as $Z_n^{(\mathrm{match})}$, $Z_n^{(1)}+Z_n^{(\mathrm{match})}$, and $Z_n^{(2)}+Z_n^{(\mathrm{match})}$, respectively.

\begin{figure}[t]
\centering
\includegraphics[width=0.98\columnwidth]{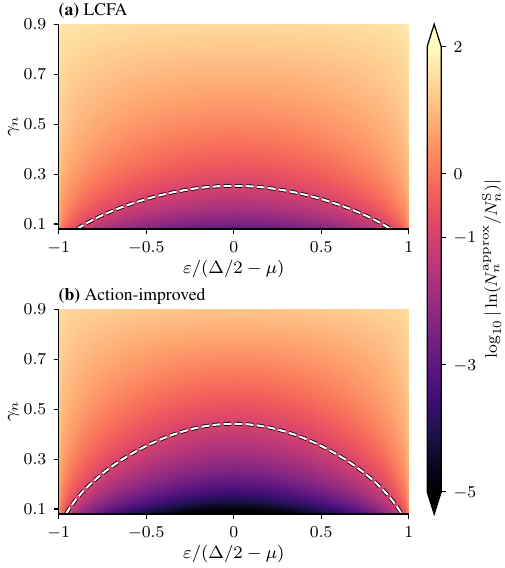}
\caption{Sauter-field accuracy maps for (a) LCFA~\eqref{eq:spatial_lcfa_spectrum} and (b) action improvement~\eqref{eq:action_improved_spectrum}, evaluated with Eqs.~\eqref{eq:sauter_lcfa_log_ratio} and \eqref{eq:sauter_action_log_ratio}. At fixed $\mu=1$, $\Lambda=30$, the vertical coordinate $\gamma_n=2\mu/\Delta$ sets $\Delta=2/\gamma_n$ and $\ell_{\mathrm S}=30\gamma_n$. The horizontal coordinate is $u_n/(1-\gamma_n)=\varepsilon/(\Delta/2-\mu)$ in the open Klein interval $|u_n/(1-\gamma_n)|<1$. The shared color scale shows $\log_{10}|\ln(N_n^{\mathrm{approx}}/N_n^{\mathrm S})|$, saturated below $-5$ and above $2$. Below the dashed contour, the absolute logarithmic discrepancy is less than $0.1$.}
\label{fig:sauter_accuracy}
\end{figure}

Figure~\ref{fig:sauter_approximations} compares the Sauter spectra at $\ell_{\mathrm S}=5$ and $20$ for fixed $\Delta=4$ and $\mu=1$. Increasing the width at fixed potential drop leaves $\gamma_n=1/2$ unchanged, increases $\Lambda$ from $10$ to $40$, and reduces the peak strength $\mathcal E_0/m^2$ from $0.4$ to $0.1$, suppressing pair production. Panels~(a) and (b) show the spectrum across the open Klein interval $-1<\varepsilon<1$. The central energy $p_0=U_\mathrm c$ corresponds to $\varepsilon=u_n=0$. At the lower and upper edges, $\varepsilon=-1$ and $1$, respectively, the corresponding endpoint momentum $p_\mathrm L$ or $p_\mathrm R$ vanishes. On the scale of these panels, the full-action WKB and exact spectra nearly coincide over most of the interval. Including the field-gradient correction brings the LCFA prediction closer to the exact spectrum. Panels~(c) and (d) follow the upper half of the spectrum from the center toward the upper energy edge, $p_0=U_\mathrm R-\pi_\perp$. Their horizontal coordinate measures the distance from this edge and reduces to $1-\varepsilon$ for the parameters shown. The two action residuals $Z_n^{(1)}$ and $Z_n^{(2)}$ increase monotonically toward finite limits despite the bends in their curves. The matching contribution $-\ln\mathcal B_n$ also rises over the displayed range. Its divergence in the threshold limit follows from Eq.~\eqref{eq:sauter_boundary_factor}: as $p_\mathrm R\to0$, the matching factor $\mathcal B_n$ vanishes. Thus the exact occupation tends to zero at the upper edge, while the full-action WKB estimate approaches a finite positive value.

\begin{figure}[t]
\centering
\includegraphics[width=0.98\columnwidth]{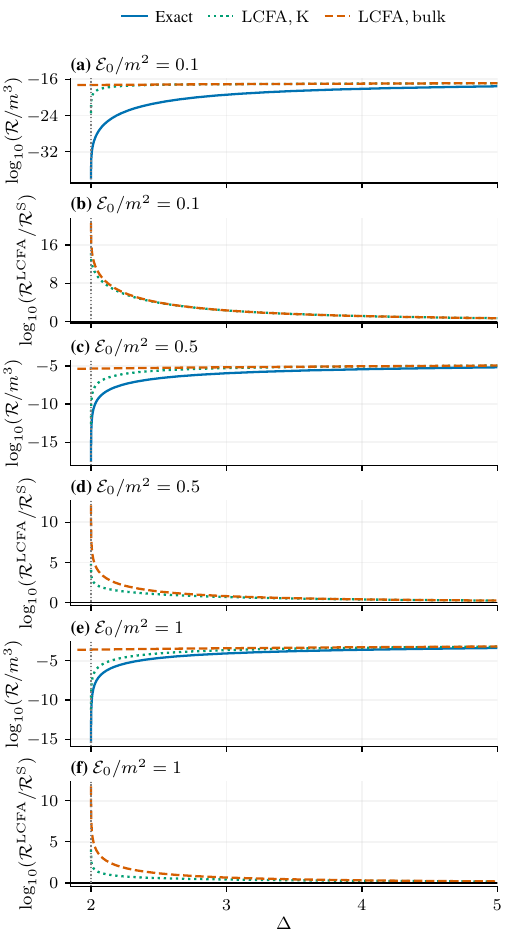}
\caption{Integrated Sauter rates in panels (a,c,e) and logarithmic LCFA-to-exact rate ratios in panels (b,d,f). Successive panel pairs correspond to $\mathcal E_0/m^2=0.1$, $0.5$, and $1$, with $\ell_\mathrm S=\Delta/[2(\mathcal E_0/m^2)]$. The exact rate follows from Eqs.~\eqref{eq:sauter_exact_spectrum} and \eqref{eq:dimensionless_pair_rate}. The restricted and bulk LCFA rates are given by Eqs.~\eqref{eq:lcfa_restricted_rate} and \eqref{eq:lcfa_bulk_rate}, respectively. The vertical dotted line marks $\Delta=2$. Only the bulk rate is nonzero below threshold. In panels (b,d,f), a logarithmic rate ratio of zero indicates agreement between the approximate and exact rates.}
\label{fig:sauter_rates}
\end{figure}

Figure~\ref{fig:sauter_accuracy} compares the approximations at fixed $\Lambda=30$ and $\mu=1$. Varying $\gamma_n$ changes the background according to $\Delta=2/\gamma_n$ and $\ell_{\mathrm S}=30\gamma_n$, hence $\mathcal E_0/m^2=1/(30\gamma_n^2)$; the transverse energy remains $\pi_\perp=m$. The dashed contour bounds the region where $|\ln(N_n^{\mathrm{approx}}/N_n^{\mathrm S})|<0.1$. On the contour, the approximate occupation exceeds the exact value by about $10.5\%$. At the central energy $\varepsilon = u_n = 0$, the contour moves from $\gamma_n\simeq0.253$ for the LCFA to $\gamma_n\simeq0.442$ when the action correction is included. The correction thus extends the range of accurate interior spectra, while both estimates lose accuracy near the channel thresholds. We use $\log_{10}$ in the colorbar for better visibility.

Figure~\ref{fig:sauter_rates} shows how the integrated rate varies with the drop $\Delta$ at fixed peak force $\mathcal E_0/m^2=0.1$, $0.5$, or $1$. Along each curve the width increases with the drop according to $\ell_\mathrm S=\Delta/[2(\mathcal E_0/m^2)]$. We underline again that Eq.~\eqref{eq:sauter_lcfa_log_ratio} explains why the LCFA overestimates the rate, unlike the analogous local approximation in the case of uniform time-dependent backgrounds (see, e.g., Ref.~\cite{aleksandrov_prd_2019}). In each open Sauter channel, the local approximation underestimates the tunneling action, $B_{0,n}\leq B_n$, and omits the factor $\mathcal B_n<1$ that further suppresses the exact occupation. The excess therefore persists after integration over the Klein zone. At $\mathcal E_0/m^2=0.1$, the restricted LCFA rate exceeds the exact rate by a factor of about $9.3\times10^7$ at $\Delta=2.1$ and by a factor of about $4.9$ at $\Delta=5$. The bulk prescription also includes contributions outside the open Klein zone and consequently gives a nonzero rate even below $\Delta=2$.

\begin{figure}[t]
\centering
\includegraphics[width=0.98\columnwidth]{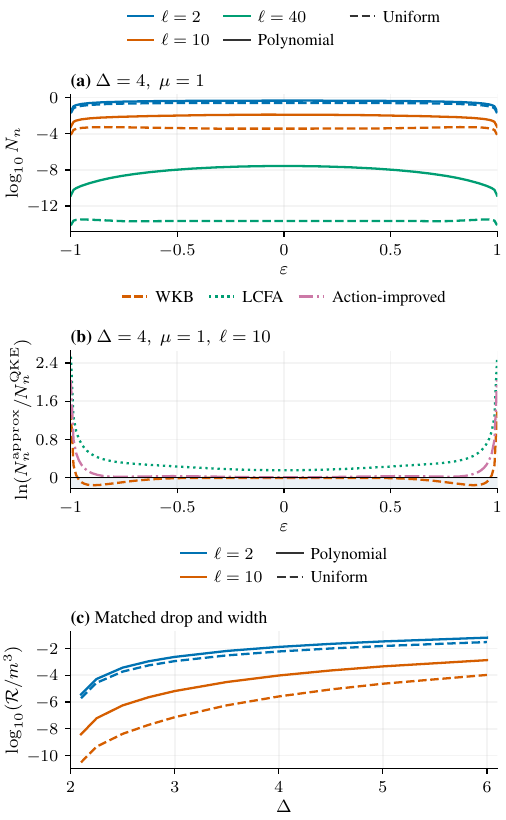}
\caption{Uniform~\eqref{eq:uniform_field_profile} and polynomial~\eqref{eq:field_polynomial} profiles. Panel~(a): QKE spectra~\eqref{eq:N_from_QKE} at $\Delta=4$, $\mu=1$, $\ell=2,10,40$. Color indicates the width. Solid curves denote the polynomial step and dashed curves the uniform step. Panel~(b): signed natural-log ratios to the polynomial QKE occupation at $\Delta=4$, $\mu=1$, $\ell=10$, for full-action WKB~\eqref{eq:spatial_action}--\eqref{eq:wkb_spectrum_definition}, LCFA~\eqref{eq:spatial_lcfa_spectrum}, and action improvement~\eqref{eq:action_improved_spectrum}; the shaded negative region denotes underestimation. Panel (c): rates~\eqref{eq:dimensionless_pair_rate} as the common potential drop varies at fixed widths $\ell=2$ and $10$. The separate equal-peak control is specified in the text.}
\label{fig:compact_profile}
\end{figure}

\subsection{Profile dependence beyond exactly solvable backgrounds}
\label{sec:profile_results}

In Figure~\ref{fig:compact_profile}(a), we compare the spectra for the uniform-field step~\eqref{eq:uniform_field_profile} and the polynomial step~\eqref{eq:field_polynomial} at $\Delta=4$ and $\mu=1$ for three widths. Panel~(b) shows that full-action WKB slightly underestimates the central occupation for the polynomial step at $\ell=10$, with $\ln(N_n^{\mathrm{WKB}}/N_n^{\mathrm{QKE}})\simeq-0.010$ at $\varepsilon=0$. In panel~(c), the drop varies along each curve. At each value of $\Delta$, the two profiles have the same width and the same open channels, but the peak force of the polynomial step is $15/8$ that of the uniform step. For $\Delta=4$ and $\ell=10$, the rate ratio is $\mathcal R^{\mathrm{poly}}/\mathcal R^{\mathrm{uni}}\simeq37$. Fixing the peak force and width instead reverses the ordering. For $\mathcal E_{\mathrm{peak}}/m^2=0.6$ and $\ell=10$, the polynomial step has a smaller drop ($\Delta_{\mathrm{poly}}=3.2$ compared with $\Delta_{\mathrm{uni}}=6$), a narrower open channel domain, and a rate about $0.13$ times that of the uniform step.

For the Sauter step, the first field-gradient correction improves the interior spectrum, while the omitted matching factor controls the full-action WKB error near threshold. The polynomial example shows that the sign of the WKB error depends on the field profile.


\section{Discussion} \label{sec:discussion}

The central result of this work is a direct connection between the canonical in/out description of pair production by a static potential step and a fixed-basis initial-value problem for three real bilinears. Our construction combines an explicit spin reduction, unit-flux asymptotic normalization, and a reciprocal endpoint-overlap formula for the physical occupation. The resulting QKE coefficients remain regular at the turning points and throughout the classically forbidden region. The bilinears should nevertheless be viewed as auxiliary mode variables: the particle number is defined only through the asymptotic projection.

Our numerical solutions of the QKEs agree with the exact results for a uniform field of finite extent and for the spatial Sauter step. The conserved flux and quadratic invariant provide internal checks on the numerical evolution. For the two compact profiles studied here, the ordering of the integrated rates at a common width depends on whether the potential drop or the peak field is held fixed. The accuracy of the semiclassical and local approximations also depends on the potential profile.

The approximation analysis also separates conceptually different operations. Exponential midpoint and Magnus methods approximate the coherent propagator for the prescribed background and converge under spatial refinement. The leading WKB action instead provides a semiclassical description of tunneling through the full potential, whereas the LCFA replaces the production process locally by a uniform-field crossing. Expanding the full-profile action about this local limit yields the first field-gradient correction to the leading tunneling exponent. For the spatial Sauter profile, the leading WKB action coincides with the exponent in an exact factorization of the spectrum, so action-truncation effects and the remaining matching prefactor can be disentangled explicitly. This comparison also shows why action-only approximations cease to be uniformly accurate near the Klein-zone boundaries.

The formulation assumes a prescribed static scalar potential depending on one spatial coordinate and the in-vacuum preparation. Vacuum polarization, radiative corrections, backreaction, and genuinely time-dependent local observables require additional ingredients. The same fixed-basis algebra extends naturally to stationary junctions in two-dimensional Dirac materials, as summarized in Appendix~\ref{app:dirac_materials}, but its physical interpretation then depends on the band occupations, degeneracy factors, and transport setup.


\section{Conclusions} \label{sec:conclusions}

We have formulated electron--positron pair production by a static electric potential step as a closed spatial evolution of three real mode bilinears and connected this evolution explicitly to the canonical in/out particle interpretation. The two spin reductions, unit-flux asymptotic data, and endpoint overlap provide a complete initial-value prescription for every open Klein-zone channel. The resulting occupation determines the outgoing particle fluxes and densities in the asymptotic regions.

The Sauter-step comparisons show how the tunneling action and the matching factor control the accuracy of local and semiclassical estimates. The field-gradient correction improves the local-field estimate in the interior of the Klein zone, while boundary matching limits action-only approximations near channel thresholds. Near the global production threshold, restricting the LCFA to the open Klein zone still leaves large errors in the integrated rate; the bulk expression remains nonzero below threshold. Spectral and integrated comparisons thus probe different limitations of the approximations.

For the tested compact profiles, the polynomial field gives a larger integrated rate than the uniform field at the same potential drop and width. The ordering reverses when the two profiles have the same peak field and width. In that comparison, the potential drops and the ranges of open channels differ. The comparison conditions are therefore essential to interpreting the profile dependence of the production rate.

\acknowledgments

This study was funded by the Russian Science Foundation, Project No.~26-72-10011. The numerical calculations presented in Sec.~\ref{sec:numerical_strategy} were performed by A.K. with support from the Icelandic Research Fund (Ranns\'oknasj\'o{\dh}ur, Grant No.~2410550).


\section*{Data availability}

The data that support the findings of this article are not publicly available. The data are available from the authors upon reasonable request.


\appendix

\section{Endpoint matrix and Pauli blocking} \label{app:endpoint_matrices}

Let $u_\mathrm R={}^+\psi_n(x_\mathrm R)$ and $\omega_\mathrm R=-\pi_0(x_\mathrm R)>\pi_\perp$. The matrix in Eq.~\eqref{eq:endpoint_matrix} is the outer product $\mathcal P_\mathrm R=(\sigma_xu_\mathrm R)(\sigma_xu_\mathrm R)^\dagger$. It is therefore positive semidefinite and of rank one, with nonzero eigenvalue $u_\mathrm R^\dagger u_\mathrm R=\omega_\mathrm R/p_\mathrm R>1$. Consequently,
\begin{equation}
\mathcal P_\mathrm R^2=\frac{\omega_\mathrm R}{p_\mathrm R}\mathcal P_\mathrm R.
\label{eq:endpoint_matrix_square}
\end{equation}
Thus $\mathcal P_\mathrm R$ is not an idempotent projector. Its normalization is fixed by the unit-flux endpoint mode and must be retained in the squared-overlap extraction~\eqref{eq:g_PR}.

The upper bound on the occupation follows from the flux invariant. For the propagated mode, $S_{n,x}=-1$ and Eq.~\eqref{eq:S_invariant} gives $S_{n,0}^2-S_{n,y}^2-S_{n,z}^2=1$. Using $\omega_\mathrm R^2=p_\mathrm R^2+\pi_\perp^2$, one obtains
\begin{multline}
(\omega_\mathrm R S_{n,0}+\pi_\perp S_{n,z})^2-p_\mathrm R^2 \\
{}=(\pi_\perp S_{n,0}+\omega_\mathrm R S_{n,z})^2+p_\mathrm R^2S_{n,y}^2\geq0,
\label{eq:fermion_bound_identity}
\end{multline}
where all bilinears are evaluated at $x_\mathrm R$. Since $\omega_\mathrm R>\pi_\perp$ and $S_{n,0}>|S_{n,z}|$, the combination on the left before squaring is positive and at least $p_\mathrm R$. The denominator of Eq.~\eqref{eq:N_from_QKE} therefore obeys
\begin{equation}
p_\mathrm{R} + (\omega_\mathrm R S_{n,0}+\pi_\perp S_{n,z}) \geq p_\mathrm{R} + p_\mathrm{R} = 2p_\mathrm{R},
\end{equation}
yielding $0<N_n\leq1$ for a finite overlap in an open channel, with zero reached as a limit.


\section{Bilinear cell propagation and Magnus accuracy} \label{app:coherent_propagation}

\subsection{Exact propagation of the three bilinears} \label{app:bilinear_cells}

For constant $\pi_0=q$, let $\mathbf S_n=(S_{n,0},S_{n,y},S_{n,z})^{\mathrm t}$. Equations~\eqref{eq:regular_QKE_0}--\eqref{eq:regular_QKE_z} give $\mathbf S_n'=\mathsf A_n(q)\mathbf S_n$, with
\begin{align}
\mathsf A_n(q)&=\begin{pmatrix}0&-2\pi_\perp&0\\-2\pi_\perp&0&2q\\0&-2q&0\end{pmatrix},\\
\mathsf A_n^3&=-4(q^2-\pi_\perp^2)\mathsf A_n.
\end{align}
The cubic identity gives $\mathbf S_n(x+d)=\mathsf T_n(d)\mathbf S_n(x)$, with
\begin{align}
\mathsf T_n(d)&=\mathbb I_3+\frac{\sin(2kd)}{2k}\mathsf A_n\nonumber\\
{}&\quad+\frac{1-\cos(2kd)}{4k^2}\mathsf A_n^2,\qquad q^2>\pi_\perp^2,\label{eq:bilinear_constant_propagating}\\
\mathsf T_n(d)&=\mathbb I_3+\frac{\sinh(2\kappa d)}{2\kappa}\mathsf A_n\nonumber\\
{}&\quad+\frac{\cosh(2\kappa d)-1}{4\kappa^2}\mathsf A_n^2,\qquad q^2<\pi_\perp^2.\label{eq:bilinear_constant_evanescent}
\end{align}
The quantities $k$ and $\kappa$ are defined in Eqs.~\eqref{eq:constant_propagating} and \eqref{eq:constant_evanescent}. At the threshold, $\mathsf T_n=\mathbb I_3+d\mathsf A_n+d^2\mathsf A_n^2/2$. These propagators coincide with the bilinear evolution obtained from $\mathsf F_n\rho_n\mathsf F_n^\dagger$. In the propagating regime, the oscillatory terms in the bilinear propagator have wave number $2k$.

\subsection{Local expansion and global error} \label{app:global_error}

On a smooth cell centered at $c$, assume bounded derivatives of $K_n$ through fourth order and set $K_j=\partial_x^jK_n(c)$. Expanding the ordered integrals about $c$ through order $d^4$ gives
\begin{align}
& \log\mathsf F_n(c+d/2,c-d/2) = dK_0+d^3\mathsf C_n+O(d^5),\\
& \mathsf C_n = \frac{K_2}{24}-\frac{[K_0,K_1]}{12}.
\end{align}
The $K_2$ term comes from the first Magnus integral~\eqref{eq:magnus_first_term}, and the commutator from the second~\eqref{eq:magnus_second_term}. The local logarithm is odd in $d$ because reversing the centered interval gives the inverse propagator. This establishes local defects $O(d^3)$ for exponential midpoint propagation and $O(d^5)$ for Eqs.~\eqref{eq:magnus_step}--\eqref{eq:magnus_exponent}~\cite{blanes_physrep_2009}.

To control accumulation, let $\mathsf F_j=\mathsf F_n(\xi_{j+1},\xi_j)$ and denote the approximate step by $\widetilde{\mathsf F}_j$. On a fixed interval of length $\mathcal L=\xi_J-\xi_0$, put $h=\max_jd_j$. The smoothness assumptions give $\|\widetilde{\mathsf F}_j-\mathsf F_j\|\leq C d_j^{p+1}$, with $p=2$ or $4$. In an induced matrix norm, bounded generators and sufficiently small $h$ also give $\|\mathsf F_j\|,\|\widetilde{\mathsf F}_j\|\leq\mathrm{e}^{\mathcal M d_j}$, with constants independent of the partition. Define $\mathsf P_J=\mathsf F_{J-1}\cdots\mathsf F_0$ and $\widetilde{\mathsf P}_J=\widetilde{\mathsf F}_{J-1}\cdots\widetilde{\mathsf F}_0$. The exact telescoping identity is
\begin{equation}
\widetilde{\mathsf P}_J-\mathsf P_J=\sum_{j=0}^{J-1}\widetilde{\mathsf F}_{J-1}\cdots\widetilde{\mathsf F}_{j+1} \big(\widetilde{\mathsf F}_j-\mathsf F_j\big)\mathsf F_{j-1}\cdots\mathsf F_0,
\label{eq:propagator_error_telescope}
\end{equation}
where empty products are the identity. Therefore,
\begin{equation}
\|\widetilde{\mathsf P}_J-\mathsf P_J\| \leq C\mathrm{e}^{\mathcal M\mathcal L}\sum_{j=0}^{J-1}d_j^{p+1} \leq C\mathcal L\mathrm{e}^{\mathcal M\mathcal L}h^p.
\label{eq:propagator_global_error}
\end{equation}
The resulting global orders are two and four, respectively.


\section{Scalar basis for the finite uniform field} \label{app:uniform_basis}

In the interaction region of the external background~\eqref{eq:uniform_field_profile}, let us introduce
\begin{align}
z(x)&=\frac{1-i}{\sqrt{\mathcal E}}\pi_0(x),\qquad z'=-(1-i)\sqrt{\mathcal E},\\
\nu&=-1-\frac{i\pi_\perp^2}{2\mathcal E}.
\end{align}
Equation~\eqref{eq:chi_eq} then takes the form of the Weber equation,
\begin{equation}
\frac{d^2\chi_n}{dz^2}+\left(\nu+\frac12-\frac{z^2}{4}\right)\chi_n=0.
\label{eq:weber_equation}
\end{equation}
An even-odd basis in the present sign convention is
\begin{align}
f_{1,n}(x)&=\mathrm{e}^{-z(x)^2/4}\,{}_1F_1\left(-\frac{\nu}{2};\frac12;\frac{z(x)^2}{2}\right),\label{eq:weber_even}\\
f_{2,n}(x)&=z(x)\mathrm{e}^{-z(x)^2/4}\,{}_1F_1\left(\frac{1-\nu}{2};\frac32;\frac{z(x)^2}{2}\right),\label{eq:weber_odd}
\end{align}
where ${}_1F_1$ is the confluent hypergeometric function normalized to one at zero. Direct substitution verifies both solutions of the finite capacitor-field equation~\cite{gavrilov_prd_2016_2}. Their values and $z$ derivatives at $z=0$ are $(1,0)$ and $(0,1)$, respectively. Since the Weber equation has no first-derivative term, their $z$-Wronskian is one. Thus
\begin{align}
f_{1,n}f_{2,n}'-f_{1,n}'f_{2,n}&=z',\label{eq:uniform_basis_wronskian}\\
\det\mathsf L_n&=-i\pi_\perp z'\neq0.\label{eq:uniform_basis_wronskian_det}
\end{align}
The determinant includes the factor $-i\pi_\perp$ from the reconstruction matrix in Eq.~\eqref{eq:uniform_spinor_basis} and establishes the invertibility required in Eq.~\eqref{eq:uniform_exact_transfer}.


\section{Spatial Sauter solution and local-field limits} \label{app:sauter_connection}

For the profile~\eqref{eq:sauter_profile}, we set $y=[1+\tanh(x/L_\mathrm S)]/2$, so that $dy/dx=2y(1-y)/L_\mathrm S$. With the parameters of Eqs.~\eqref{eq:sauter_param_u_gamma}--\eqref{eq:sauter_param_d}, the left negative-momentum solution is
\begin{align}
{}_-\chi_n(x)&={}_-C_n y^{-ia_n/2}(1-y)^{-ib_n/2}\nonumber\\
{}&\quad\times{}_2F_1(\mathfrak a_n,\mathfrak b_n;\mathfrak c_n;y),\\
\mathfrak a_n&=1+i\left(\Lambda-\frac{a_n+b_n}{2}\right),\\
\mathfrak b_n&=-i\left(\Lambda+\frac{a_n+b_n}{2}\right),\\
\mathfrak c_n&=1-ia_n.
\end{align}
The powers use real logarithms for $0<y<1$. Substitution into Eq.~\eqref{eq:chi_eq} gives the Gauss equation with these parameters. Since $y\sim\mathrm{e}^{2x/L_\mathrm S}$ on the left, the mode approaches ${}_-C_n\mathrm{e}^{-ip_\mathrm Lx}$. Here ${}_-C_n$ is fixed by Eq.~\eqref{eq:C_flux_L} with $\omega_\mathrm L=\pi_0(-\infty)>0$; similarly, let $\omega_\mathrm R=-\pi_0(+\infty)>0$.

As $y\to1$, the factors $(1-y)^{-ib_n/2}$ and $(1-y)^{+ib_n/2}$ correspond to longitudinal momenta $+p_\mathrm R$ and $-p_\mathrm R$, respectively, in the right asymptotic region. The Gauss connection identity yields the coefficient of the first power before flux normalization:
\begin{align}
k_{+,n}&=\frac{\Gamma(\mathfrak c_n)\Gamma(\mathfrak c_n-\mathfrak a_n-\mathfrak b_n)}{\Gamma(\mathfrak c_n-\mathfrak a_n)\Gamma(\mathfrak c_n-\mathfrak b_n)}\nonumber\\
&=\frac{\Gamma(1-ia_n)\Gamma(ib_n)}{\Gamma(-id_{+,n})\Gamma(1+id_{-,n})}.
\label{eq:sauter_scalar_connection}
\end{align}
Equation~\eqref{eq:chi_decomposition_left} fixes $-g({}^+|{}_-)_n=({}_-C_n/{}^+C_n)k_{+,n}$. Therefore,
\begin{align}
|g({}_-|{}^+)_n|^2&=\left(\frac{{}_-C_n}{{}^+C_n}\right)^2|k_{+,n}|^2,\\
\left(\frac{{}_-C_n}{{}^+C_n}\right)^2&=\frac{p_\mathrm R(\omega_\mathrm R+p_\mathrm R)}{p_\mathrm L(\omega_\mathrm L+p_\mathrm L)}.
\end{align}
The identities $|\Gamma(ix)|^2=\pi/[x\sinh(\pi x)]$ and $|\Gamma(1+ix)|^2=\pi x/\sinh(\pi x)$ lead to
\begin{align}
|k_{+,n}|^2&=\frac{a_nd_{+,n}}{b_nd_{-,n}}\frac{\sinh(\pi d_{+,n})\sinh(\pi d_{-,n})}{\sinh(\pi a_n)\sinh(\pi b_n)},\label{eq:sauter_prefactor_cancellation_1}\\
\frac{a_nd_{+,n}}{b_nd_{-,n}}&=\left(\frac{{}_-C_n}{{}^+C_n}\right)^{-2}.\label{eq:sauter_prefactor_cancellation_2}
\end{align}
The second equality follows from $\omega_j^2-p_j^2=\pi_\perp^2$ and $\omega_\mathrm L+\omega_\mathrm R=2U_0$. It cancels the scalar prefactor against the flux normalization, yielding the spinor spectrum~\eqref{eq:sauter_exact_spectrum} through Eq.~\eqref{eq:N_created}, in agreement with Ref.~\cite{gavrilov_prd_2016}.

The normalization of the local crossing in Sec.~\ref{sec:spatial_lcfa} can be checked by holding $\mathcal E_0$ and $\pi_\perp$ fixed, setting $U_0=\mathcal E_0L_\mathrm S$ and $p_0=U_\mathrm c$, and taking $L_\mathrm S\to\infty$. With $r_n=\sqrt{1-\pi_\perp^2/(\mathcal E_0^2L_\mathrm S^2)}$, the exact spectrum gives
\begin{align}
\ln N_n^{\mathrm S}&=-\frac{2\pi\pi_\perp^2}{\mathcal E_0(1+r_n)}\nonumber\\
{}&\quad+2\ln\frac{1-\mathrm{e}^{-2\pi\mathcal E_0L_\mathrm S^2r_n}}{1-\mathrm{e}^{-2\pi\mathcal E_0L_\mathrm S^2}}.
\label{eq:uniform_limit_log_spectrum}
\end{align}
As $r_n\to1$, the logarithmic term vanishes, and
\begin{equation}
\lim_{L_\mathrm S\to\infty}N_n^{\mathrm S}=\exp\left(-\frac{\pi\pi_\perp^2}{\mathcal E_0}\right).
\label{eq:normalized_uniform_crossing}
\end{equation}
Retaining the scalar-to-flux normalization before taking the limit recovers the full uniform-field crossing result, not only its leading WKB exponent.


\section{Stationary junctions in two-dimensional Dirac materials} \label{app:dirac_materials}

The fixed-basis reduction extends to stationary scalar junctions in two-dimensional Dirac materials~\cite{allor_prd_2008,gavrilov_prd_2012}. Restore $\hbar$ and consider one valley $\tau=\pm1$ with constant isotropic velocity $v_\mathrm F$ and half-gap $\Delta_\mathrm g\geq0$:
\begin{align}
H_\tau&=v_\mathrm F\big[\tau\sigma_x(-i\hbar\partial_x)+\sigma_y p_y\big]+\Delta_\mathrm g\sigma_z+U(x),\\
\epsilon_{\perp,\mathrm g}&=\sqrt{\Delta_\mathrm g^2+v_\mathrm F^2p_y^2}.
\label{eq:material_model}
\end{align}
The gap parameter is different from the dimensionless potential drop $\Delta$ in Sec.~\ref{sec:numerical_strategy}. The matrices $X_\mathrm g=\tau\sigma_x$ and $h_{\perp,\mathrm g}=v_\mathrm Fp_y\sigma_y+\Delta_\mathrm g\sigma_z$ anticommute, with $h_{\perp,\mathrm g}^2=\epsilon_{\perp,\mathrm g}^2\mathbb I_2$. For $\epsilon_{\perp,\mathrm g}>0$, choose a normalized $+1$ eigenvector of $h_{\perp,\mathrm g}/\epsilon_{\perp,\mathrm g}$ and its $X_\mathrm g$ partner. If $c_n$ contains the physical spinor coefficients in this basis, set $\psi_{n,\mathrm g}=\sqrt{v_\mathrm F}\,c_n$ to normalize the Pauli flux to the physical longitudinal number flux. The stationary equation is
\begin{equation}
\psi_{n,\mathrm g}'=\frac{i\pi_0(x)\sigma_x-\epsilon_{\perp,\mathrm g}\sigma_y}{\hbar v_\mathrm F} \, \psi_{n,\mathrm g},\qquad n=(p_0,p_y).
\label{eq:material_generator}
\end{equation}
Thus the bilinear QKEs follow by replacing $\pi_\perp$ with $\epsilon_{\perp,\mathrm g}$ and dividing their right-hand sides by $\hbar v_\mathrm F$. For $j=\mathrm L,\mathrm R$, define $\kappa_j=\sqrt{\pi_0^2(x_j)-\epsilon_{\perp,\mathrm g}^2}=v_\mathrm F|p_{x,j}|$, which has units of energy. The unit-flux data and extraction formula read
\begin{align}
S_{n,0}^{\mathrm g}(x_\mathrm L)&=\frac{\pi_0(x_\mathrm L)}{\kappa_\mathrm L},\qquad S_{n,y}^{\mathrm g}(x_\mathrm L)=0,\\
S_{n,z}^{\mathrm g}(x_\mathrm L)&=\frac{\epsilon_{\perp,\mathrm g}}{\kappa_\mathrm L},\qquad S_{n,x}^{\mathrm g}=-1,\\
N_n^{\mathrm g}&=\frac{2\kappa_\mathrm R}{\kappa_\mathrm R-\pi_0(x_\mathrm R)S_{n,0}^{\mathrm g}(x_\mathrm R)+\epsilon_{\perp,\mathrm g}S_{n,z}^{\mathrm g}(x_\mathrm R)}.\label{eq:material_spectrum}
\end{align}
The open interband domain is $U_\mathrm L+\epsilon_{\perp,\mathrm g}<p_0<U_\mathrm R-\epsilon_{\perp,\mathrm g}$. With the relevant incoming valence channels filled and conduction channels empty, the pair rate per unit transverse length and the local uniform-field estimate are
\begin{align}
\mathcal R_\mathrm g&=\frac{g_\mathrm d}{(2\pi\hbar)^2}\int\limits_{\epsilon_{\perp,\mathrm g}<\mathbb U/2} \! dp_y \int\limits_{U_\mathrm L+\epsilon_{\perp,\mathrm g}}^{U_\mathrm R-\epsilon_{\perp,\mathrm g}} \! dp_0 \, N_n^{\mathrm g},\label{eq:material_rate}\\
N_n^{\mathrm{g,LCFA}}&=\exp\left[-\frac{\pi\epsilon_{\perp,\mathrm g}^2}{\hbar v_\mathrm F\mathcal E(x_0)}\right].\label{eq:material_lcfa}
\end{align}
Here $g_\mathrm d=4$ when the two real-spin and two valley sectors are independent and have identical spectra; it replaces the QED spin factor two. The exterior speed $|v_x|=v_\mathrm F\kappa_j/|\pi_0(x_j)|$ fixes the flux-to-density conversion. The LCFA uses the positive-slope crossing $U(x_0)=p_0$ and the qualifications of Sec.~\ref{sec:spatial_lcfa}. At $\Delta_\mathrm g=p_y=0$, the normalized transverse matrix is undefined; direct evolution in the $X_\mathrm g$ eigenbasis instead gives perfect transmission, $N_n^{\mathrm g}=1$, for the ideal open normal-incidence channel.

Finally, we note that the correspondence assumes a prescribed scalar potential, constant gap and velocity, and negligible intervalley scattering. A device current also depends on contact occupations and relaxation: a static junction in global equilibrium does not sustain a production current, and contact-limited stationary transport differs from temporal carrier accumulation~\cite{smolyansky_particles_2020}. Spatially varying gaps, backreaction, and photon emission require additional dynamics.


\section{Brief instructions for use}\label{app:brief_instructions}

Set the reduced Planck constant and light speed to $\hbar=c=1$. Let $m$ be the electron mass, $e<0$ its charge, $A_0(x)$ the electrostatic potential, and $U(x)=eA_0(x)$ the nondecreasing potential energy. The electric field is $E(x)=-A_0'(x)$. Fix a channel $n=(p_0,\mathbf p_\perp)$, where $p_0$ is the conserved energy and $\mathbf p_\perp=(p_y,p_z)$ the conserved transverse momentum. Define
\begin{equation}
\pi_0(x)=p_0-U(x),\qquad \pi_\perp=\sqrt{m^2+\mathbf{p}_\perp^2}.
\label{eq:brief_kinematics}
\end{equation}
Choose $x_\mathrm L<x_\mathrm R$ in the constant exterior regions and set $U_j=U(x_j)$ for $j=\mathrm L,\mathrm R$. An open pair-producing channel requires
\begin{align}
U_\mathrm L+\pi_\perp&<p_0<U_\mathrm R-\pi_\perp,\label{eq:brief_domain}\\
p_j&=\sqrt{(p_0-U_j)^2-\pi_\perp^2}>0,
\quad j=\mathrm L,\mathrm R.\label{eq:brief_momenta}
\end{align}
Thus $\pi_0(x_\mathrm L)>\pi_\perp$ and $\pi_0(x_\mathrm R)<-\pi_\perp$. Note that no open channel exists if $U_\mathrm R-U_\mathrm L\leq2m$.

For an auxiliary complex two-component mode $\psi_n=(u, v)^\mathrm{t}$, fix the basis by
\begin{equation}
\psi_n'=i\begin{pmatrix}0&\pi_0+\pi_\perp\\\pi_0-\pi_\perp&0\end{pmatrix}\psi_n.
\label{eq:brief_spinor}
\end{equation}
The four real bilinears read
\begin{align}
S_{n,0}&=|u|^2+|v|^2,& S_{n,z}&=|u|^2-|v|^2, \label{eq:brief_bilinears_1} \\
S_{n,x}&=2\operatorname{Re}(u^*v),&S_{n,y}&=2\operatorname{Im}(u^*v).
\label{eq:brief_bilinears_2}
\end{align}
These are auxiliary quantities that do not yield local particle occupations.

Then solve the system
\begin{align}
S_{n,0}'(x)&=-2\pi_\perp S_{n,y}(x),\label{eq:brief_qke_0}\\
S_{n,y}'(x)&=-2\pi_\perp S_{n,0}(x)+2\pi_0(x)S_{n,z}(x),\label{eq:brief_qke_y}\\
S_{n,z}'(x)&=-2\pi_0(x)S_{n,y}(x),\label{eq:brief_qke_z}\\
S_{n,x}'(x)&=0,\label{eq:brief_qke_x}
\end{align}
from $x_\mathrm L$ to $x_\mathrm R$, with negative-unit-flux initial data
\begin{align}
\bigl(S_{n,0},S_{n,y},S_{n,z}\bigr)(x_\mathrm L)
&=\frac{1}{p_\mathrm L}\bigl(\pi_0(x_\mathrm L),0,\pi_\perp\bigr), \label{eq:brief_initial_1} \\
S_{n,x}(x_\mathrm L)&=-1.
\label{eq:brief_initial_2}
\end{align}
Numerical integration should preserve the following quantities:
\begin{equation}
S_{n,x}=-1,\qquad S_{n,0}^2-S_{n,y}^2-S_{n,z}^2=1.
\label{eq:brief_invariant}
\end{equation}

For the initial vacuum with no incoming particles, the mean number of created pairs per spin and channel can then be evaluated as
\begin{equation}
N_n=\frac{2p_\mathrm R}{p_\mathrm R-\pi_0(x_\mathrm R)S_{n,0}(x_\mathrm R)+\pi_\perp S_{n,z}(x_\mathrm R)}.
\label{eq:brief_occupation}
\end{equation}
Both spin channels give the same $N_n$, with $0\leq N_n\leq1$.

The unit-flux initial data and the final overlap require $p_\mathrm L,p_\mathrm R>0$, so threshold values are obtained by taking limits from within the open Klein zone. Across a bounded jump of $U$, all four bilinears are continuous. For a profile with asymptotically constant tails, such as the Sauter step, use the limiting potentials $U_\mathrm L$ and $U_\mathrm R$ for the asymptotic channel data and move the numerical endpoints outward until $N_n$ is stable at the desired precision.

\end{document}